\documentclass{aa}
\usepackage{graphicx}
\usepackage{txfonts}
\usepackage{pdflscape}          
\usepackage{placeins}           
\usepackage{url}
\usepackage{hyperref}
\hypersetup{
    colorlinks=true,
    citecolor=blue,
    linkcolor=blue,
    filecolor=magenta,
    urlcolor=cyan,
}
\newcommand{\Gaia}{\textit{Gaia}}

\newcommand{\gbp}{G_{\rm BP}}
\newcommand{\grp}{G_{\rm RP}}

\newcommand{\taucen}{\tau_{\rm cen}}
\newcommand{\tauspec}{\tau_{\rm spec}}
\newcommand{\tauphot}{\tau_{\rm phot}}

\makeatletter
\newcommand{\citeplong}[1]{{\def\NAT@nmfmt##1{{\NAT@up##1}}\citep{#1}}}
\makeatother

\begin{document}

   \title{Continuum reverberation mapping of active galactic nuclei with \Gaia\ DR4}
   \subtitle{Photometric and spectroscopic constraints on accretion-disc sizes}
   \titlerunning{Continuum reverberation mapping of AGN with \Gaia\ DR4}
   \authorrunning{F. Pozo Nu\~nez et al.}
   \author{F. Pozo Nu\~nez\inst{1}\href{https://orcid.org/0000-0002-6716-4179}{\includegraphics[scale=0.5]{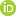}}
          \and
          J. W. Seib\inst{2}\href{https://orcid.org/0009-0007-7791-4002}{\includegraphics[scale=0.5]{orcidicon.png}}
          }
   \institute{Astroinformatics, Heidelberg Institute for Theoretical Studies, Schloss-Wolfsbrunnenweg 35, 69118 Heidelberg, Germany\\
\email{francisco.pozon@gmail.com}
\and
Zentrum f\"ur Astronomie der Universit\"at Heidelberg, Landessternwarte, K{\"o}nigstuhl 12, 69117 Heidelberg, Germany
}
   \date{Received ??, 2026; accepted ??, 2026}

  \abstract
{Continuum reverberation mapping of active galactic nuclei (AGN) often yields accretion-disc
sizes larger than those predicted by the standard thin-disc model. The interpretation of these
measurements is complicated by the contribution of emission lines and other reprocessed
emission within broad photometric bands.}
{We investigate the potential of \Gaia\ Data Release~4 (DR4) for continuum reverberation mapping
and examine how emission-line contributions and rest-frame wavelength coverage affect measurements of accretion-disc sizes.}
{We cross-matched a compilation of 1187 AGN targeted by
previous reverberation-mapping programmes with Gaia DR4
and selected 62 objects for the analysis of their epoch
spectroscopy and photometry. Continuum light curves were extracted from the low-resolution
BP and RP spectra using a forward model of the \Gaia\ instrumental response. Time delays were
measured with the interpolated cross-correlation function, using the median of the resampled centroid
distribution and the centroid of the original light curves. Control stars and simulations
were used to assess precision, lag recovery and selection biases.}
{We obtained 47 valid spectroscopic continuum lag estimates,
of which 19 are statistically significant.
The median delay of the sample is overestimated by
more than a factor of two when only significant
measurements are considered. Photometric delays are
systematically longer than spectroscopic continuum delays
by $3.3\pm1.0$\,d, with simulations indicating that broad
emission lines account for approximately half of this
difference. For AGN at $z<0.5$, the broadband spectroscopic
continuum delays exceed the thin-disc predictions by
factors of 3 to 5. Restricting the measurements to common
rest-frame wavelength intervals of 340-450 and 500-740\,nm
reduces these factors to 1-2. At rest-frame wavelengths
of 740--950\,nm, the delays range from about 8 to 17\,d
relative to the continuum at 450-600\,nm.}
{\Gaia\ DR4 opens new possibilities for continuum
reverberation mapping of AGN populations. Our results suggest
that the apparent accretion-disc size discrepancy depends
strongly on the rest-frame wavelength coverage of the
observations and the contribution of additional reprocessed
emission.}


   \maketitle
   \nolinenumbers

\section{Introduction}\label{sec:introduction}

The ultraviolet and optical continuum emission of active galactic 
nuclei (AGN) is thought to originate predominantly from an accretion 
disc surrounding a supermassive black hole. In a geometrically thin, optically thick disc
the temperature falls with radius as $T\propto R^{-3/4}$, so that the radius emitting at
wavelength $\lambda$ grows as $\lambda^{4/3}$ \citep{Shakura1973}. If variations of the inner
regions drive the emission further out, longer wavelengths respond later. Continuum
reverberation mapping (CRM) uses the delays between wavelengths to measure the size of the disc
\citep{Collier1999,Cackett2021}.

Intensive campaigns on nearby Seyfert galaxies have measured such delays from the ultraviolet to
the near-infrared
\citep[e.g.,][]{Edelson2015,Fausnaugh2016,Cackett2018,HernandezSantisteban2020,Kara2021}.
The delays increase with wavelength, but they are often about three times longer than
predicted \citep{Fausnaugh2016,Cackett2018}. Survey light curves have extended the measurements
to tens to hundreds of quasars
\citep{Jiang2017,Mudd2018,Homayouni2019,Yu2020,Guo2022,GuoWJ2022,Jha2022}. Several of these
studies find delays two to four times the prediction \citep{Jiang2017,Guo2022,Jha2022}. Others
agree with it when all measured delays are used \citep{Homayouni2019,Yu2020}.

Proposed explanations include diffuse continuum emission from the broad-line region
\citep[BLR;][]{Lawther2018,Korista2019,Netzer2022}, inhomogeneous discs \citep{Dexter2011}
and a reprocessor more distant than the disc \citep{Cackett2022}. Three properties of the
measurements also affect the result. First, a broad photometric band mixes
the disc continuum with broad emission lines and with other reprocessed emission, which respond
later than the disc \citep{Chelouche2012,Fausnaugh2016}. Second, the rest wavelengths covered
by a pair of bands change with redshift, so that the share of this additional emission differs
from object to object. Third, survey light curves yield a significant delay for a minority of
the monitored objects, and the detected delays are biased towards large values
\citep{Homayouni2019}. How well a delay is recovered also depends on the
redshift and on the time sampling \citep{PozoNunez2023,PozoNunez2024}.

Two observational strategies reduce the first effect. Continuum light curves can be extracted
from spectra in regions between the lines, as was done for NGC\,5548, NGC\,4593 and NGC\,4151
\citep{Fausnaugh2016,Cackett2018,Feng2026}. Alternatively, narrow or medium bands can be placed
between the strong lines. Such bands gave delays that follow $\lambda^{4/3}$ with a disc
1.8 times larger than predicted in Mrk\,509 \citep{PozoNunez2019}. They were also applied to
PG\,2130+099 and MCG\,08-11-011 \citep{Fian2022,Fian2023} and, as medium bands, to a quasar at
$z=2.66$ \citep{PozoNunez2025}. Both strategies generally require dedicated monitoring campaigns, 
limiting their application to large samples of AGN. Survey studies have instead limited the
line flux in their bands \citep{Jiang2017,Homayouni2019}.

The \Gaia\ mission \citep{GaiaCollaboration2026} combines properties of both approaches. Each
transit of a source gives a flux in the $G$ band and two low-resolution spectra from the blue
and red photometers, BP and RP, which cover 330--680\,nm and 640--1050\,nm. The fourth data
release \citep[DR4;][]{GaiaCollaboration2026} contains these epoch spectra and the epoch
photometry of the same transits over 66 months. \Gaia\ DR4 therefore offers the opportunity to obtain homogeneous, 
nearly simultaneous light curves at multiple wavelengths for large 
samples of AGN without the need for dedicated monitoring campaigns. Within the spectra the strong lines can be
separated from the continuum. The sampling is sparse, with a median interval of about one month
between visits. \Gaia\ light curves have served to catalogue variable AGN
\citep{Carnerero2026}. To our knowledge, a delay between wavelengths has not been measured
with \Gaia\ data before.

In this work we investigate the potential of \Gaia\ DR4 for CRM with 62 AGN from previous
reverberation-mapping (RM) programmes. We compare the delays between continua extracted from the
epoch spectra with those of the epoch photometry of the same transits. We quantify the recovery
of the delays and the bias of selecting significant detections with simulations. We then
examine how the comparison with thin-disc predictions depends on the rest wavelengths covered.
Section~\ref{sec:data} describes the \Gaia\ data and sample selection.
Section~\ref{sec:lightcurves} presents the extraction of the continuum light
curves and the assessment of their measurement precision.
Sections~\ref{sec:delays} and~\ref{sec:results} describe the lag
measurement methodology and present the delays of the sample and their
reliability. We compare them with thin-disc predictions in
Sect.~\ref{sec:tdcomparison}, examine the delays at longer wavelengths
in Sect.~\ref{sec:lagspectrum}, and discuss the implications in
Sect.~\ref{sec:discussion}. Our conclusions are
summarised in Sect.~\ref{sec:conclusions}. Further methodological details
are provided in the appendices.
Throughout this work, we adopt a flat $\Lambda$CDM
cosmology with $H_0=70$\,km\,s$^{-1}$\,Mpc$^{-1}$
and $\Omega_{\rm m}=0.3$.

\section{Data and sample}\label{sec:data}

\subsection{\Gaia\ DR4 data products}\label{sec:products}

A transit is the passage of a source through one of
the two fields of view of \Gaia.
DR4 \citep{GaiaCollaboration2026} provides the spectra
of individual transits for the first time.
For every source, we retrieved the epoch spectra,
epoch photometry and mean spectrum from the \Gaia\
archive \citep{deBruijne2026}.

We construct three sets of light curves from the Gaia epoch photometry and spectroscopy. 
These comprise the published epoch photometry in $G$, $G_{\rm BP}$ and $G_{\rm RP}$, the spectroscopically extracted BP and RP continua, and light curves from ten wavelength windows within the epoch spectra. 
By separating the strongest emission-line complexes from the continuum, we can assess their contribution to the broadband photometric delays. 
The wavelength windows allow us to investigate the wavelength dependence of the delays and compare measurements over common rest-frame intervals.

The transits of a source come in groups, because it passes through both fields of view within
a few hours. We call a group of transits separated by less than 0.5\,d a visit. We assume that intrinsic variability within a visit is
negligible compared with the measurement uncertainties.
The scatter among transits within a visit can therefore
be used to estimate the uncertainty of individual measurements. The 62 AGN of our sample have between 27 and 60 visits with
a usable BP spectrum (median 42) over a median baseline of 5.3\,yr, with a median
interval of 34\,d between visits.

\subsection{Sample selection}\label{sec:sample}

\begin{figure}
\centering
\includegraphics[width=\hsize]{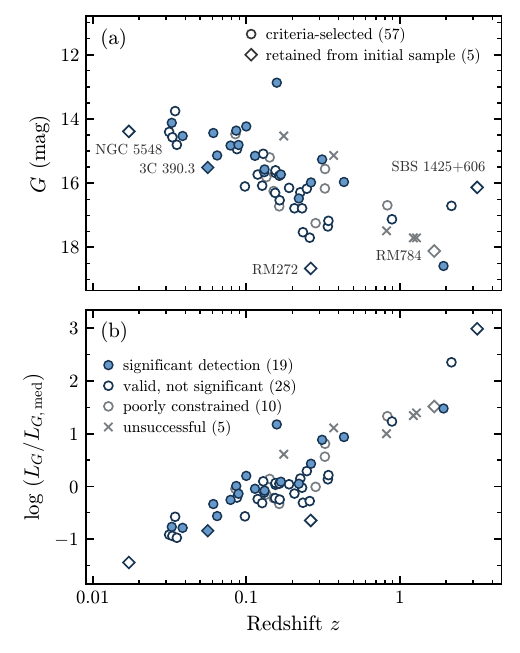}
\caption{Apparent $G$ magnitudes \textit{(a)} and
$G$-band luminosities relative to the sample median
\textit{(b)} as a function of redshift.
Circles represent the 57 AGN satisfying all selection
criteria and diamonds the five retained from the initial
sample. Filled, open dark, open grey, and crossed symbols
indicate significant, valid but non-significant, poorly
constrained, and unsuccessful lag measurements,
respectively (Sect.~\ref{sec:validity}).}
\label{fig:sample}
\end{figure}

\begin{figure*}
\centering
\includegraphics[width=\textwidth]{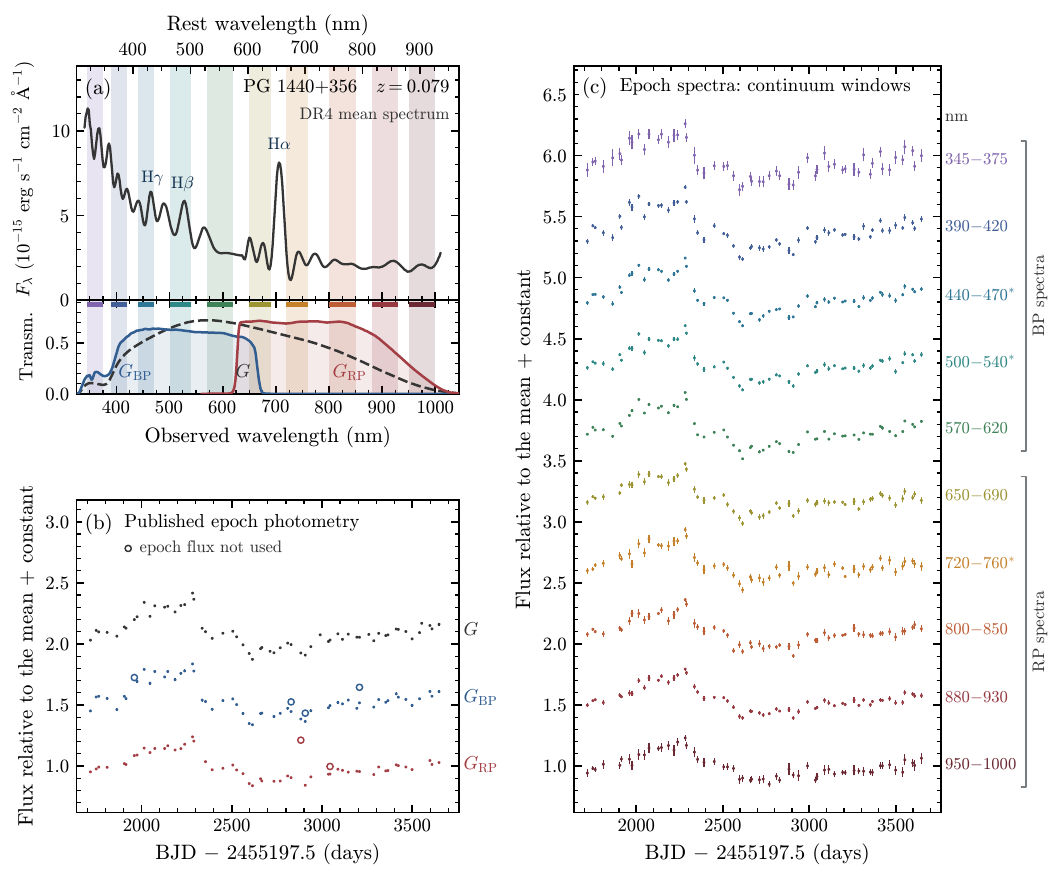}
\caption{\Gaia\ DR4 spectroscopy and photometry of
PG\,1440+356. \textit{(a)} Calibrated mean spectrum
with the ten continuum windows (shaded) and the
passbands of $G$, $\gbp$ and $\grp$
\citep{Montegriffo2026,GaiaDR4Passbands}.
The oscillations near strong emission lines arise from
the spectral reconstruction, whereas our forward modelling
uses the spectral coefficients directly.
\textit{(b)} Published epoch photometry, with error bars
including calibration uncertainties.
\textit{(c)} Light curves extracted from the BP and RP
spectra, labelled by their observed wavelength intervals.
Asterisks indicate windows that are not line-free.
All light curves are normalised to their mean and
vertically shifted by multiples of 0.55.
Open symbols indicate rejected photometric measurements
(Sect.~\ref{sec:photometry}).}
\label{fig:products}
\end{figure*}

Our parent sample is drawn from a compilation of 1187 AGN
targeted by previous RM campaigns \citep{Seib2026}, of
which 465 have published emission-line delays. Most
objects have independent black-hole mass and luminosity
estimates. Of the 744 objects with Gaia DR4 epoch spectra, mean
spectra, and epoch photometry, 732 have secure Gaia
counterparts after excluding 12 quasars from
\citet{Lira2018}. The different stages of the sample
selection are summarised in Table~\ref{tab:stages}.

To establish and validate our methodology, we initially
selected ten AGN covering a broad range of apparent
magnitudes, redshifts, and emission-line properties.
We selected another 20 from 102 relatively bright AGN
with published emission-line delays, ranked according
to their catalogue properties, Gaia DR3 variability,
published emission-line delays, and predicted continuum
delays. These 30 AGN form the initial sample.

Based on the initial sample, we established uniform
selection criteria for the entire candidate pool.
We required at least 25 expected visits,
$G=12.9$-$18.7$, an expected variability amplitude
at least three times the measurement uncertainty per
visit, no dominant host-galaxy contribution, and an
available monochromatic luminosity measurement.
The expected sampling, precision, and variability
amplitude were estimated from Gaia catalogue quantities
(Appendix~\ref{app:criteria}). These criteria are
independent of the published emission-line delays
and predicted continuum delays.

A total of 57 AGN satisfied all criteria, including
25 from the initial sample and 32 additional AGN.
We retained the five remaining AGN from the initial
sample to avoid excluding objects after measuring
their continuum delays. No object was selected or
excluded on the basis of its measured Gaia continuum
delay. We also report the statistics separately for
the 57 AGN satisfying all criteria.

Figure~\ref{fig:sample} shows the apparent magnitudes
and relative $G$-band luminosities of the 62 AGN as
a function of redshift ($z=0.017$-$3.19$).
Although no upper redshift limit was imposed, 53 AGN
are at $z<0.5$, with no objects between $z=0.433$
and $z=0.82$. Since only four valid lag estimates
were obtained at higher redshifts, where Gaia probes
shorter rest-frame wavelengths, we focus our comparison
with thin-disc predictions and our physical interpretation
on AGN at $z<0.5$.

Our selection favours bright, strongly variable type 1
AGN and is not representative of the general AGN
population. The initial sample preferentially includes
AGN with long emission-line delays. We retained eight
objects with possible jet contributions and 12 with
estimated Eddington ratios above unity to assess
their influence on the sample statistics.

\section{Continuum light curves}\label{sec:lightcurves}

Figure~\ref{fig:products} shows the \Gaia\ DR4 mean
spectrum, epoch photometry, and light curves extracted
from the ten continuum windows of PG\,1440+356
($z=0.079$, $G=14.8$), which was observed in 60 visits.

\subsection{Forward model of the epoch spectra}\label{sec:forward}\label{sec:epochspectra}\label{sec:published}

The BP and RP epoch spectra provided in DR4 each 
consist of 60 samples on a pseudo-wavelength grid, 
with fluxes and corresponding uncertainties in 
units of electrons per second (see Sect.~25.18.9 
of the Gaia DR4 documentation\footnote{\url{https://gea.esac.esa.int/archive/documentation/GDR4/}}). 
The epoch spectra are partially calibrated and retain a 
dependence on the instrumental configuration of each transit, 
including the field of view, the position on the detector, 
and the time of observation. Consequently, spectra obtained 
at different epochs cannot be directly compared to measure 
intrinsic source variability. To account for these instrumental effects, we adopt a forward 
modelling approach in which a model of the source spectrum is 
projected into the instrumental configuration of each transit \citep{GaiaCollaboration2026}. The mean spectrum of a source in one band is
described by published coefficients $\vec{b}$ in a basis of spline functions
\citep{Montegriffo2026}. The samples predicted for transit $j$ are
\begin{equation}\label{eq:forward}
  \vec{p}_j = \tens{A}_j\,\tens{D}_j\,\vec{b} .
\end{equation}
Here, $\mathbf{D}_j$ is the design matrix that evaluates 
the spectral basis functions on the sampling grid of transit 
$j$, and $\mathbf{A}_j$ is the corresponding instrumental 
response matrix, accounting for the response function, 
the line-spread function, and flux losses \citep{Carrasco2021}. We evaluated both matrices with
\mbox{GaiaXPy}~3.0.0 \citep{GaiaXPy} and the instrument model released with DR4
(Appendix~\ref{app:forward}).

\subsection{Spectral decomposition}\label{sec:components}

Equation~(\ref{eq:forward}) predicts the observed spectrum  of a non-variable source at each transit. 
To account for the spectral variability of AGN, we decompose the DR4 mean spectrum into continuum and emission-line components. 
The components are defined separately for each source and photometer, with their amplitudes allowed to vary independently at each transit (Appendix~\ref{app:components}). 
We considered the emission-line complexes Ly$\alpha$ with \ion{N}{v}, \ion{C}{iv}, \ion{C}{iii}], \ion{Mg}{ii}, H$\beta$ with [\ion{O}{iii}], and H$\alpha$ with [\ion{N}{ii}]. 
The predicted samples of transit $j$ are
\begin{equation}\label{eq:model}
  \vec{m}_j = \tens{A}_j\tens{D}_j
     \left[g_j\,\vec{b}_C+h_j\,\vec{b}_S+\sum_L\ell_{L,j}\,\vec{e}_L\right]
     +\beta_j\,\vec{1} .
\end{equation}
Here $\vec{b}_C$ and $\vec{e}_L$ are the coefficient vectors of the continuum and of the line
complexes, and $\vec{b}_S$ is that of the continuum multiplied by
$\ln(\lambda/\lambda_{\rm p})$, with $\lambda_{\rm p}$ a pivot wavelength. The amplitudes are
the continuum scale $g_j$ at the pivot, a change of the continuum slope $h_j$, the line fluxes
$\ell_{L,j}$ in units of their means, and a residual background $\beta_j$. These parameters are determined by a linear fit 
to the observed spectrum of each transit. The slope term accounts for changes in the spectral 
shape of the continuum, reducing the degeneracy between 
continuum colour variations and emission-line variability. The pivot wavelengths have medians of
519\,nm in BP and 768\,nm in RP.

The fitted continuum amplitudes $g_j$ provide the BP and RP continuum light curves relative to the DR4 mean spectrum of each source. 
Although the strongest emission-line complexes are separated, the extracted continuum may still contain contributions from the host galaxy, blended Fe\,II emission, unresolved emission lines, and diffuse continuum emission from the BLR. 
We refer to these light curves throughout the paper as the spectroscopically extracted continua.

\subsection{Continuum windows}\label{sec:windows}

To investigate the wavelength dependence of the continuum 
variability, we extracted light curves from ten fixed 
observed-frame wavelength windows. For each window, we 
computed the ratio of observed to predicted counts,
\begin{equation}\label{eq:window}
  c_{w,j} = \frac{\sum_{i\in w}o_{ji}-N_w\,\hat\beta_j}{\sum_{i\in w}p_{ji}} .
\end{equation}
Here $o_{ji}$ are the observed samples, $N_w$ is the number of samples in window $w$,
$\hat\beta_j$ is the fitted background, and $p_{ji}$ the prediction of Eq.~(\ref{eq:forward}).
Five windows lie in BP, between 345 and 620\,nm,
and five in RP, between 650 and 1000\,nm
(Fig.~\ref{fig:products}a,c). A window is classified as line-free if none of the considered 
emission-line complexes covers more than 10\,\% of its 
wavelength interval at the redshift of the object and if it 
lies redwards of Ly$\alpha$ (Appendix~\ref{app:components}). 
This classification does not exclude contributions from weak 
or unresolved emission lines. Each object has 3 to 9 line-free windows, with a median of 7.

\begin{figure*}
\centering
\includegraphics[width=\textwidth]{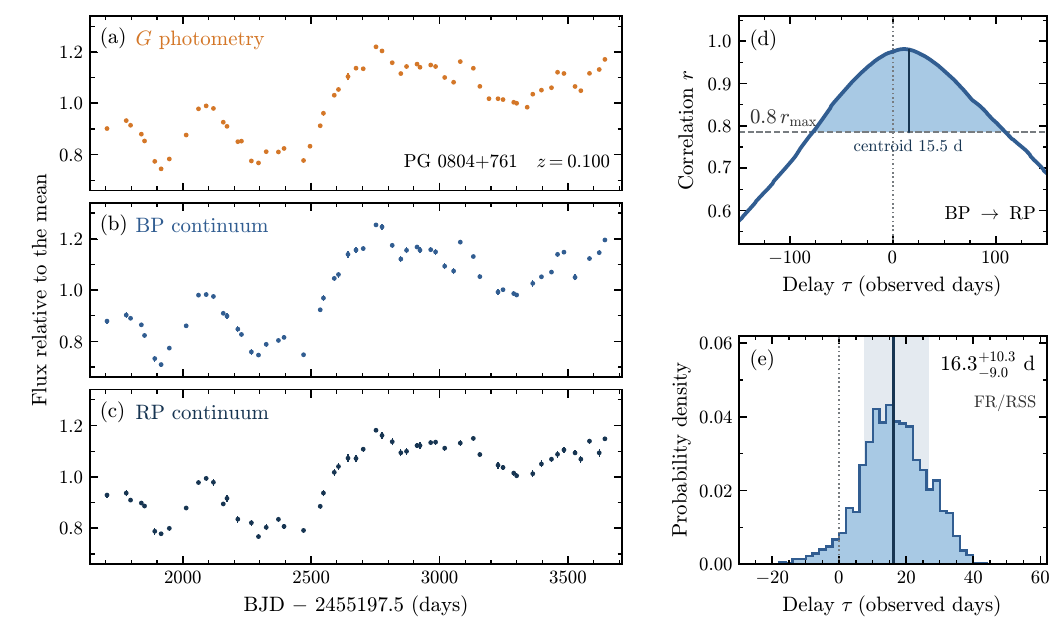}
\caption{Continuum lag measurement for PG\,0804+761.
\textit{(a)--(c)} Normalised light curves of the $G$-band
photometry and the spectroscopically extracted BP and RP
continua. \textit{(d)} ICCF of the BP and RP continua.
The shaded region ($r\geq0.8\,r_{\rm max}$) defines
the interval used to compute the centroid (vertical line).
\textit{(e)} CCCD from the FR/RSS realisations, with
the median delay and its central 68\,\% interval
indicated by the vertical line and shaded region,
respectively. All delays are in the observed frame.}\label{fig:lc}
\end{figure*}

\subsection{Uncertainties, epoch photometry and precision}\label{sec:errors}\label{sec:variability}\label{sec:photometry}

For each source and light curve, the formal measurement 
uncertainties were increased when necessary to account for 
the scatter among transits within individual visits. The value of a visit is the weighted mean of its transits.
\label{sec:controlstars}
To estimate the additional calibration uncertainties,
we selected two apparently non-variable single stars
within $0.5^\circ$ of each AGN and within 0.6 mag of
its $G$ magnitude. The 124 control stars were observed
during the same Gaia scans as the AGN and processed
in the same way. For each AGN, we defined the calibration
uncertainty as the mean excess scatter between visits of its
two control stars and added it in quadrature to the
visit uncertainties (Appendix~\ref{app:errorscale}).
The measurement uncertainties and calibration uncertainties
are summarised in Table~\ref{tab:precision}.

We retained only epoch photometric fluxes with valid 
processing flags that contributed to the \Gaia\ mean 
photometry. The published uncertainties were increased 
following the DR4 prescription \citep{GaiaDR4PhotErrRenorm} 
(Appendix~\ref{app:photometry}).
Since the published $\gbp$ and $\grp$ fluxes may include 
counts from masked samples or samples outside the valid 
range of our instrumental model, we rejected measurements 
for which these counts exceeded 5\,\% of the counts 
in the modelled samples. This criterion is independent 
of the measured variability and time delays.

\label{sec:starfloors}
Figure~\ref{fig:precision} shows the scatter of the
control-star light curves as a function of $G$ magnitude,
allowing us to compare the photometric and
spectrophotometric precision.
For the spectroscopically extracted continua, the mean
excess scatter is 0.45\% in both bands.
For sources brighter than $G\approx15$, the epoch
photometry provides higher precision, whereas for
sources fainter than $G\approx16.5$, the continuum
light curves extracted from the spectra achieve higher
precision. The typical variability amplitudes of the
AGN are considerably larger than the measurement
uncertainties.

\section{Delay measurement}\label{sec:delays}

\subsection{Cross-correlation and uncertainties}\label{sec:iccf}\label{sec:frrss}

We measured the time delay between the BP and RP light 
curves using the interpolated cross-correlation function \citep[ICCF;][]{Gaskell1986,White1994}. For a trial
delay $\tau$ each light curve in turn was interpolated linearly at the shifted times of the
other, without extrapolation. The cross-correlation function $r(\tau)$ is the mean of the two
correlation coefficients, evaluated from $-150$ to $+150$\,d in steps of
1\,d. The centroid is
\begin{equation}\label{eq:centroid}
  \taucen = \frac{\sum_{n} r(\tau_n)\,\tau_n}{\sum_{n} r(\tau_n)} ,
\end{equation}
where the summation extends over the contiguous interval 
around the maximum correlation coefficient $r_{\rm max}$ 
for which $r\geq0.8\,r_{\rm max}$. The centroid was accepted if $r_{\rm max}\geq0.2$ 
and if the interval did not extend beyond either 
boundary of the lag-search range. 
The settings were fixed before the cross-correlation functions were
inspected (Appendix~\ref{app:iccf}).

Uncertainties were estimated by flux randomisation and
random subset selection \citep[FR/RSS;][]{Peterson1998,Peterson2004}
with 2000 realisations. We adopted the median of the
resulting cross-correlation centroid distribution (CCCD)
as the time delay and its central 68\,\% interval to
estimate the uncertainties. For calculations requiring
a symmetric uncertainty, we adopted half the width of
this interval. The centroid of the ICCF computed directly from 
the original light curves, without randomisation and 
resampling, is reported as a second estimate of the same 
delay (Sect.~\ref{sec:recovery}). We refer to the two values 
as the FR/RSS median and the ICCF centroid. All delays are given in 
the observed frame unless otherwise stated, with
positive delays indicating that the red light curve
lags the blue one.

Figure~\ref{fig:lc} illustrates the measurement for
PG\,0804+761 ($z=0.100$, $G=14.2$, 56 visits), one of the
objects with the longest delays. Its ICCF centroid is
15.5\,d and its FR/RSS median $16.3^{+10.3}_{-9.0}$\,d.
This delay is about half the 
median interval between visits, and its 
68\,\% interval extends about 10\,d on either side. 
Our main results therefore rest on the statistics of 
the sample rather than on individual delays.

\begin{table*}
\caption{Continuum delays of the sample and of its subsets, in observed days.}\label{tab:summary}
\centering

\begin{tabular}{lrrrccrrcc}
\hline\hline
 & & \multicolumn{4}{c}{Spectroscopic continua} & \multicolumn{3}{c}{Photometry} & $\tauphot-\tauspec$ \\
Subset & $N$ & $N_{\rm val}$ & $N_{\rm det}$ & median (d) & centroid (d) & $N_{\rm val}$ & $N_{\rm det}$ & median (d) & mean (d) \\
\hline
All objects & 62 & 47 & 19 & 5.4 (4.9--7.4) & 6.3 (4.4--9.5) & 44 & 26 & 10.0 (9.3--14.4) & $3.3\pm1.0$ \\
Criteria satisfied & 57 & 43 & 18 & 6.3 (5.2--8.8) & 7.6 (4.8--9.7) & 39 & 23 & 9.7 (9.0--14.3) & $3.3\pm1.0$ \\
$z<0.5$ & 53 & 43 & 18 & 6.3 (5.2--8.8) & 7.6 (4.8--9.7) & 41 & 25 & 9.7 (9.3--14.3) & $3.3\pm1.0$ \\
\hline
Initial sample & 30 & 25 & 15 & 10.2 (7.4--11.5) & 11.3 (8.9--12.4) & 23 & 16 & 17.1 (16.0--17.9) & $4.8\pm1.6$ \\
Additional sample & 32 & 22 & 4 & 4.1 (2.3--5.1) & 4.6 (3.8--6.3) & 21 & 10 & 8.6 (8.5--9.0) & $2.3\pm1.2$ \\
\hline
\end{tabular}

\tablefoot{$N$ is the number of objects, $N_{\rm val}$ the number of valid estimates and
$N_{\rm det}$ the number of significant detections among them. The medians are computed from the valid estimates 
(FR/RSS medians and, for the spectroscopic continua, 
ICCF centroids derived directly from the original 
light curves), with the 68\,\% interval of a bootstrap over objects. The last
column is the weighted mean of the paired differences.}
\end{table*}

\subsection{Valid estimates and significant detections}\label{sec:validity}\label{sec:zerotest}

We distinguish whether a lag estimate is valid from 
whether it is significant, and apply the same criteria 
to the observed and simulated light curves. A lag estimate 
is considered valid if the ICCF computed directly from
the original light curves and at least 50\,\% of the
FR/RSS realisations yield accepted centroids.
A valid estimate has a defined delay and uncertainty,
but the delay need not differ from zero.
Measurements yielding a lag estimate but not
satisfying the validity criteria are classified as
poorly constrained, while those yielding no lag
estimate are classified as unsuccessful.

To assess the statistical significance of the measured
delays, we simulated continuum light curves for each object
using its temporal sampling and measurement uncertainties.
The continuum variability was modelled as a damped random
walk \citep{Kelly2009}. Under the null hypothesis of zero
intrinsic delay, both bands follow the same underlying
light curve. Each simulated pair of light curves was analysed following
the same procedure as the observed light curves
(Appendix~\ref{app:fullsims}). The corresponding two-sided $p$-value was computed
as $p_0=(n_{\rm ext}+1)/(N_0+1)$, where $N_0$ is
the number of valid simulated delays and $n_{\rm ext}$
the number with absolute values greater than or equal
to that of the measured delay.
Valid estimates are classified as significant
detections if $p_0<0.05$, and as non-significant
otherwise.

The characteristic delay
of the sample is given by the median of all valid
estimates, whether significant or not, because retaining
only the significant detections biases the median towards
longer delays (Sect.~\ref{sec:selectionbias}). Its
uncertainty is the central 68\,\% interval of a bootstrap
over the objects.

\section{Continuum delays of the sample}\label{sec:results}

\subsection{Delays between the BP and RP continua}\label{sec:resclasses}\label{sec:subsets}

\begin{figure}
\centering
\includegraphics[width=\columnwidth]{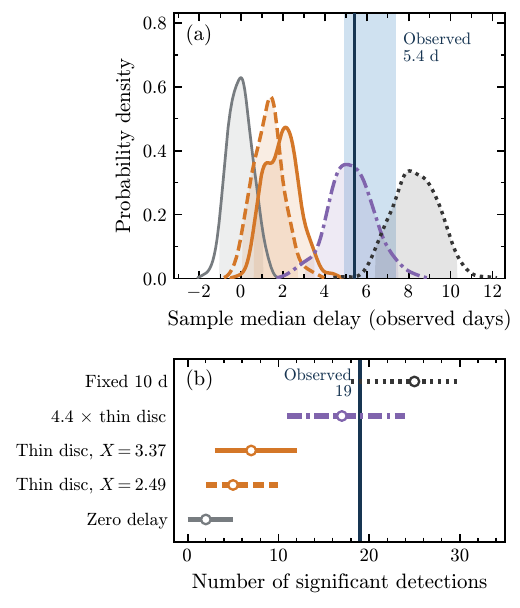}
\caption{Comparison of observed and simulated continuum
delays. \textit{(a)} Distributions of the median delay
of all valid estimates in 200 simulated samples for
five input delay prescriptions, with their central
95\,\% intervals shaded. The vertical line and band
indicate the observed median and its 68\,\% interval.
\textit{(b)} Number of significant detections.
Circles and bars indicate the simulated medians and
their central 95\,\% intervals, and the vertical line
the observed number. All delays refer to the
spectroscopically extracted continua in the observed
frame.}\label{fig:population}
\end{figure}

We obtained valid lag estimates between the
spectroscopically extracted BP and RP continua, $\tauspec$,
for 47 of the 62 AGN, of which 19 are significant
detections. For the remaining objects, ten lag estimates
are poorly constrained and five measurements are unsuccessful.
Table~\ref{tab:summary} summarises the delays of the
sample and of its subsets, and Table~\ref{tab:objects}
lists the individual measurements.

The valid estimates have a median delay of 5.4\,d, with a
68\,\% interval of 4.9--7.4\,d. The ICCF centroids
give a median of 6.3\,d (4.4--9.5\,d).
Of the 47 delays, 43 are positive (one-sided sign 
test, $p=1.4\times10^{-9}$), so that the RP continuum 
lags the BP continuum in most objects.

To test whether this result could arise without an 
intrinsic delay, we simulated the whole sample 200 times 
for each of five prescribed delays, measuring and 
classifying every object in the same way as the 
observations (Appendix~\ref{app:fullsims}). 
Figure~\ref{fig:population} compares the observed median 
delay and number of significant detections 
with their distributions in the simulated samples. 
Without an intrinsic delay, the median lies between 
$-1.0$ and $+1.0$\,d in 95\,\% of the samples, and the 
number of significant detections between 0 and 5. 
None of the 200 samples reaches either observed value. 
The delay between the BP and RP continua of the sample 
is therefore different from zero.

Restricting the analysis to the 57 AGN
satisfying all selection criteria yields a median delay
of 6.3 d (5.2--8.8 d). The delay of the sample is therefore
not driven by the five objects retained from the initial
sample. At $z<0.5$, excluding objects with possible jet
contributions and with Eddington ratios above unity gives
a median delay of 5.9\,d, compared with 6.3\,d. The objects
with measured black-hole masses have a median delay of
6.3\,d (Appendix~\ref{app:subsets}).

\label{sec:sets}
The median delay of the initial sample is 10.2\,d
(7.4--11.5\,d), compared with 4.1\,d (2.3--5.1\,d)
for the 32 additional AGN, whose selection did not
involve emission-line delays (Sect.~\ref{sec:sample}).
The median of the additional AGN is not
reached by the same objects in any of the simulated
samples with zero intrinsic delays. Differences in
luminosity and redshift account for only part of the
difference between the two subsamples
(Sect.~\ref{sec:thindisc}, Appendix~\ref{app:subsets}).

\subsection{Comparison of photometric and spectroscopic delays}\label{sec:photspec}

\label{sec:paired}
For every object we also measured $\tauphot$, the delay between the epoch photometry in
$\gbp$ and $\grp$, with the same settings as $\tauspec$. Because both come from the same
transits, the uncertainty of their difference was estimated by a paired FR/RSS, in which one
random subset of visits serves both pairs of light curves (Appendix~\ref{app:paired}).

\begin{figure}
\centering
\includegraphics[width=\hsize]{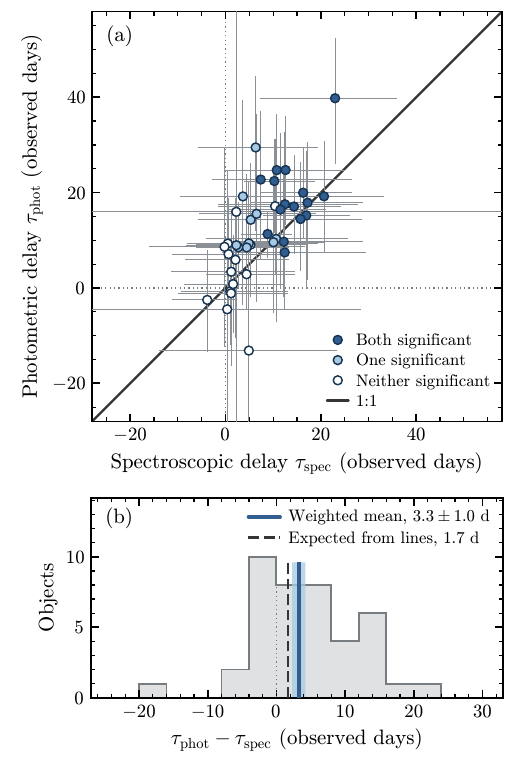}
\caption{Comparison of photometric and spectroscopic
delays for the 41 AGN with valid estimates of both.
\textit{(a)} Delays between the $\gbp$ and
$\grp$ light curves versus those between the BP and
RP continua, with their 68\,\% uncertainties.
The symbol filling indicates the significance of
the two measurements. The solid line indicates equality.
\textit{(b)} Distribution of the paired differences.
The solid line and shaded region indicate the weighted
mean and its uncertainty, and the dashed line the
expected contribution from broad emission lines.
All delays are in the observed frame.}\label{fig:photspec}
\end{figure}

From the epoch photometry, we obtained valid lag estimates
for 44 AGN, with a median observed-frame delay of
10.0\,d (9.3--14.4\,d, Table~\ref{tab:summary}).
Of these AGN, 41 also have valid spectroscopic lag
estimates. Figure~\ref{fig:photspec} compares the photometric
and spectroscopic delays of these AGN. On average, the photometric
delays are longer than the spectroscopic delays by
$3.3\pm1.0$\,d (weighted mean).
Although only three of the 41 differences exceed twice
their uncertainties, the photometric delays are systematically
longer when considering the sample as a whole.

The longer photometric delays can be partly explained
by the contribution of broad emission lines to the
Gaia photometric bands. Simulations with the published
line delays indicate that
these lines increase the photometric delays by
approximately 1.7\,d, accounting for about half of
the measured difference (Appendix~\ref{app:linesim}).
Differences in the effective wavelengths of the
photometric and spectroscopic light curves are
expected to increase the photometric delays by only
about 6\,\%, assuming $\tau\propto\lambda^{4/3}$.

The photometric delays remain longer, by $2.7\pm1.1$\,d,
when the rejected epoch fluxes are retained
(Sect.~\ref{sec:photometry}, Appendix~\ref{app:outliers}),
and by $3.0\pm0.8$\,d when the correlated measurement
uncertainties of the photometry and the extracted continua
are taken into account (Appendix~\ref{app:paired}).

\begin{figure*}
\centering
\includegraphics[width=\textwidth]{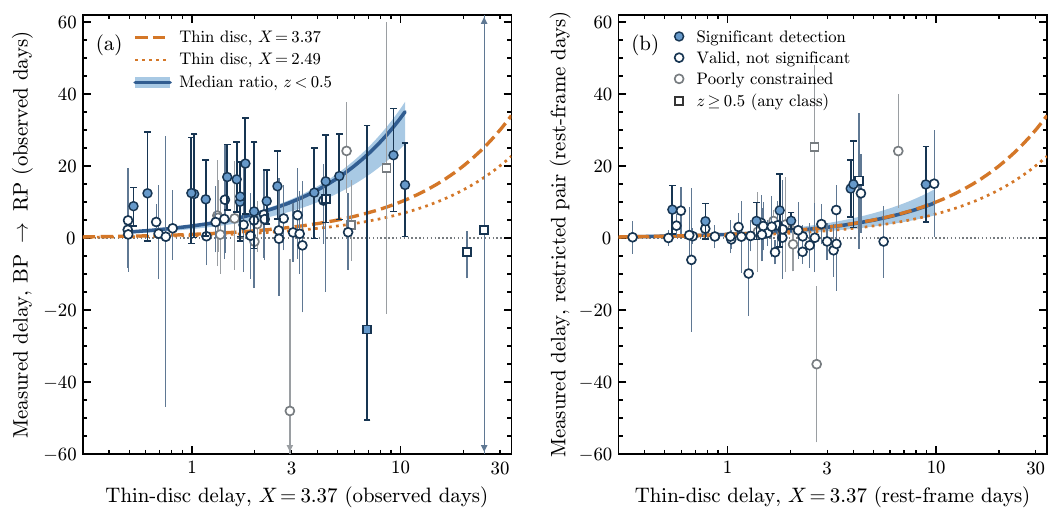}
\caption{Measured versus predicted thin-disc delays for
the BP and RP continua in the observed frame \textit{(a)}
and the restricted rest-frame wavelength pair
(340--450 and 500--740\,nm) \textit{(b)}.
Error bars indicate the central 68\,\% intervals of
the FR/RSS distributions in (a) and their symmetrised
values in (b).
The dashed and dotted lines indicate the thin-disc
predictions for $X=3.37$ and $X=2.49$, respectively.
The solid line and shaded region represent the median
ratio of measured to predicted delays and its 68\,\%
interval for AGN at $z<0.5$. Arrowheads indicate
uncertainties extending beyond the plotted range.}\label{fig:thindisc}
\end{figure*}

\begin{table*}
\caption{Measured delays against the thin-disc prediction at $z<0.5$ for five pairs of
wavelengths, for the FR/RSS median and the ICCF centroid and for both normalisations.}\label{tab:ratios}
\centering

\begin{tabular}{lcrccccc}
\hline\hline
 & Rest wavelengths & & Median delay & \multicolumn{2}{c}{FR/RSS median} & \multicolumn{2}{c}{Centroid} \\
Pair & (nm) & $N_{\rm val}$ & (d) & $X=2.49$ & $X=3.37$ & $X=2.49$ & $X=3.37$ \\
\hline
BP and RP continua & 450 $\rightarrow$ 676 & 43 & 5.4 (4.5--7.8) & 5.0 (3.7--5.4) & 3.3 (2.5--3.6) & 5.1 & 3.4 \\
\hline
All line-free windows & 406 $\rightarrow$ 746 & 43 & 6.4 (5.5--10.1) & 4.2 & 2.8 & 5.1 & 3.4 \\
RP windows $\le740$\,nm & 406 $\rightarrow$ 642 & 45 & 3.7 (3.5--4.0) & 2.5 & 1.7 & 3.0 & 2.0 \\
Restricted pair & 373 $\rightarrow$ 626 & 45 & 1.4 (0.6--2.6) & 1.5 (1.0--2.1) & 1.0 (0.6--1.4) & 2.3 & 1.6 \\
Red pair & 560 $\rightarrow$ 820 & 38 & 12.0 (6.8--13.7) & 10.4 & 6.9 & 9.4 & 6.3 \\
\hline
\end{tabular}

\tablefoot{The first row is the pair of the spectroscopically extracted BP and RP continua. The
others are the composites of line-free continuum windows of Sect.~\ref{sec:windowdelays}. The
rest wavelengths are medians over the objects, $N_{\rm val}$ is the number of valid estimates,
and the median delay is that of the FR/RSS medians in rest-frame days with its 68\,\%
interval. The last four columns give the median ratio of measured to predicted delay.}
\end{table*}

\subsection{Reliability of the measured delays}\label{sec:validation}\label{sec:recovery}\label{sec:injection}\label{sec:degrade}

The continuum delays of interest are generally shorter
than the median sampling interval of the Gaia light
curves. However, the recovery of these delays also
depends on the characteristic timescales and amplitudes
of the intrinsic variability, the measurement uncertainties,
and the number of observations. The long-term variations
of AGN sampled by Gaia over approximately five years
allow us to investigate delays shorter than the typical
sampling interval.

To test whether the procedure produces a delay where
none is expected, we measured the time delay
between the $\gbp$ epoch photometry and the continuum
light curves extracted from the BP spectra of the AGN.
Since both light curves cover approximately the same
wavelength range, we expect their relative delay to be
close to zero, despite differences in spectral weighting
and emission-line contributions. For the 58 objects
with a lag estimate, the weighted mean delay is
$0.1\pm1.4$ d, consistent with zero.

To measure how accurately a known delay is recovered, we repeated the simulations of
Sect.~\ref{sec:validity} with delays injected between the two bands
(Appendix~\ref{app:refsims}).
Figure~\ref{fig:recovery} compares the recovered and
injected delays for the individual objects and for
the simulated samples of Sect.~\ref{sec:resclasses}.

For simulations with zero intrinsic delay, the typical
central 95\,\% interval of the recovered delays for
individual objects extends approximately from $-10$ to
$+10$ d. The median delay of the sample is considerably
better constrained (Sect.~\ref{sec:resclasses}).
For an input delay of 10\,d in every object, the
median recovered delays among valid estimates are
8.3\,d using the FR/RSS median and 9.1\,d using the ICCF
centroid.
Both underestimate the injected delay, with a larger bias for the FR/RSS median.
Delays of the size of the thin-disc prediction are recovered with a median ratio of 0.76 to the injected value.
Short delays are therefore underestimated rather than overestimated by the procedure.
All probabilities derived from the simulations
hold for the variability, transfer-function and error models that were simulated.

\subsection{Selection bias}\label{sec:selectionbias}

Retaining only the significant detections biases the
characteristic delay of a sample towards longer values,
because such a selection preferentially retains delays
that are large relative to their uncertainties.
In our sample, the 19 significant detections alone have
a median delay of 12.5 d, more than twice that of all
valid estimates. The simulated samples show the same effect.
When every object has the delay predicted by the thin-disc
model (Sect.~\ref{sec:thindiscmethod}, $X=2.49$), with a
true median of 1.4\,d, the significant detections alone have a median of
9.6\,d (Fig.~\ref{fig:recovery}b).
The selection bias becomes more pronounced as the intrinsic
delays decrease relative to the measurement uncertainties 
(Appendix~\ref{app:selection}). 
Including all valid estimates substantially reduces this
bias.

\section{Comparison with thin-disc predictions}\label{sec:tdcomparison}

\begin{figure*}
\centering
\includegraphics[width=\textwidth]{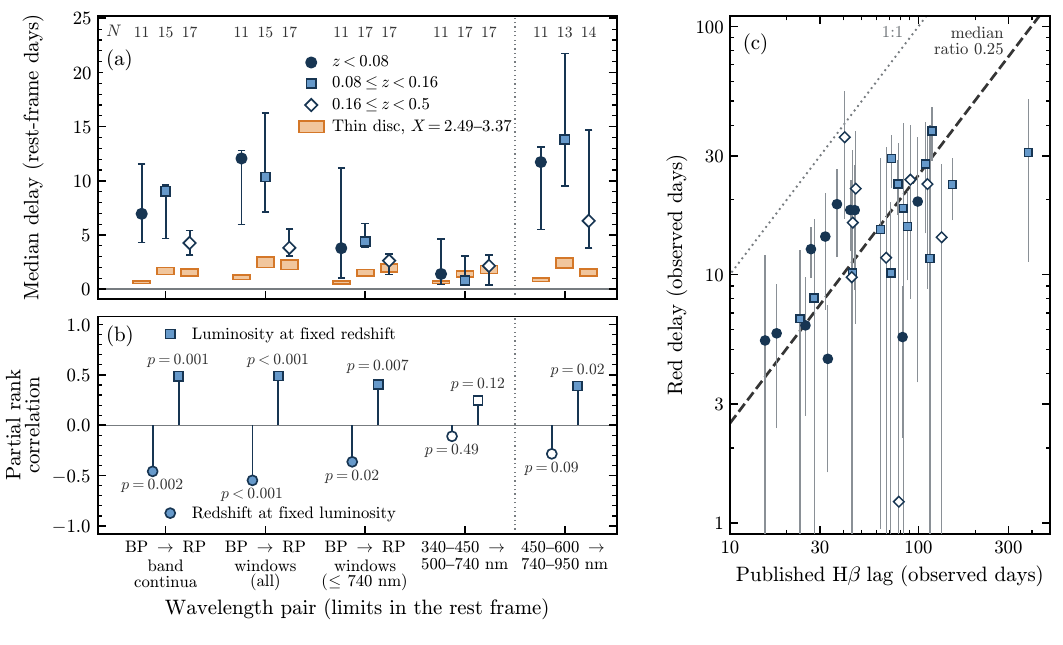}
\caption{Dependence of the continuum delays on rest-frame
wavelength coverage. \textit{(a)} Median rest-frame
delays for the five wavelength pairs in three redshift
intervals. Error bars indicate the 68\,\% intervals,
$N$ the number of valid estimates, and boxes the median
thin-disc predictions for $X=2.49$-$3.37$.
\textit{(b)} Partial rank correlations of the delays
with redshift at fixed luminosity (circles) and with
luminosity at fixed redshift (squares).
Open symbols indicate $p\geq0.05$.
\textit{(c)} Continuum delays at 740-950\,nm relative
to the continuum at 450-600\,nm compared with the
published H$\beta$ delays. Both delays are expressed
in the observed frame. The dashed line indicates
the median ratio and the dotted line equality.}\label{fig:restcoverage}
\end{figure*}

\subsection{Thin-disc prediction}\label{sec:thindiscmethod}

We compare the measured delays with the predictions of 
the standard thin-disc model \citep{Fausnaugh2018,Cackett2018,PozoNunez2019} for the characteristic radius 
of emission at rest-frame wavelength $\lambda$,
\begin{equation}\label{eq:thindisc}
  R_\lambda = \left(\frac{X\,k_{\rm B}\,\lambda}{h\,c}\right)^{4/3}
  \left[\frac{G\,M_{\rm{BH}}}{8\pi\,\sigma_{\rm SB}}\,\frac{L_{\rm Edd}}{\eta\,c^{2}}\,(3+\kappa)\,
  \dot m_{\rm E}\right]^{1/3}.
\end{equation}
Here $M_{\rm{BH}}$ is the black-hole mass, $L_{\rm Edd}$ the 
Eddington luminosity, $\dot{m}_{\rm E}=L_{\rm bol}/L_{\rm Edd}$ 
the Eddington ratio, $L_{\rm bol}$ the bolometric luminosity, 
$\eta$ the radiative efficiency, and $\kappa$ the ratio 
of external to viscous heating. The quantities $k_{\rm B}$, 
$h$, $c$, $G$, and $\sigma_{\rm SB}$ are the Boltzmann 
constant, Planck constant, speed of light, gravitational 
constant, and Stefan--Boltzmann constant, respectively. 
The factor $X$ accounts for the range of disc temperatures 
contributing to the emission at a given wavelength. 
The  predicted delay between two rest-frame wavelengths 
$\lambda_1<\lambda_2$ is 
$\tau_{\rm td}=(R_{\lambda_2}-R_{\lambda_1})/c$\label{eq:tdpred}
in the rest frame and $(1+z)\tau_{\rm td}$ in the observed 
frame. We adopted $\eta=0.1$ and $\kappa=1$ and considered 
two disc normalisations. The value $X=2.49$ corresponds to 
the flux-weighted radius, while $X=3.37$ corresponds to the 
radius weighted by the response of the disc to temperature 
variations. The latter predicts delays 
that are larger by a factor of 1.5. Black-hole masses were homogenised to a common virial 
factor scale where reverberation measurements were available. 
For five objects without measured masses, we assumed an 
Eddington ratio of 0.1. Bolometric luminosities were estimated 
from published monochromatic luminosities using bolometric 
corrections (Appendix~\ref{app:masses}).

\subsection{Measured and predicted delays}\label{sec:thindisc}\label{sec:tdbroad}

At $z<0.5$, the delays measured between the BP and RP
continua are longer than predicted by median factors
of 5.0 for $X=2.49$ and 3.3 for $X=3.37$.
Figure~\ref{fig:thindisc}a compares the measured and
predicted delays of the individual AGN, and
Table~\ref{tab:ratios} lists the median ratios.
Using the ICCF centroids yields similar factors
of 5.1 and 3.4,
respectively.

To test whether thin-disc delays could yield delays as
long as observed through the measurement procedure, we used the
simulated samples of Sect.~\ref{sec:resclasses} in which
every object has its predicted delay. The
95\,\% range of their median ends at 2.7\,d for $X=2.49$
and at 3.5\,d for $X=3.37$. In neither case does any of
the 200 samples reach the observed median of 5.4\,d or
the observed number of significant detections
(Fig.~\ref{fig:population}). Under the
assumptions of our simulations, these results indicate
that the measured delays between the BP and RP continua
are systematically longer than predicted by the adopted
thin-disc model.

The discrepancy between
the measured and predicted delays is considerably
larger for AGN at lower redshifts.
For $X=2.49$, the ratio of measured to predicted
delay decreases from 14.8 at $z<0.08$ to
3.7 at $0.08\leq z<0.16$ and 3.5 at
$0.16\leq z<0.5$.

\label{sec:dependence}
The measured delays increase with luminosity at fixed
redshift (partial rank correlation of $+0.41$,
$p=0.004$) and decrease with redshift at fixed
luminosity ($-0.45$, $p=0.002$). However, they do not
correlate with the delays predicted by the thin-disc
model ($+0.04$, $p=0.77$). Simulated samples in which the predicted delays are
multiplied by a constant factor of 4.4
(Fig.~\ref{fig:population}) cannot reproduce the observed
lack of correlation.
The observed trends cannot therefore be reproduced
by increasing the predicted accretion-disc sizes
by a common factor.
Since these trends were identified after measuring the
broadband delays, the corresponding $p$-values should
be regarded as exploratory.

\begin{figure*}
\centering
\includegraphics[width=\textwidth]{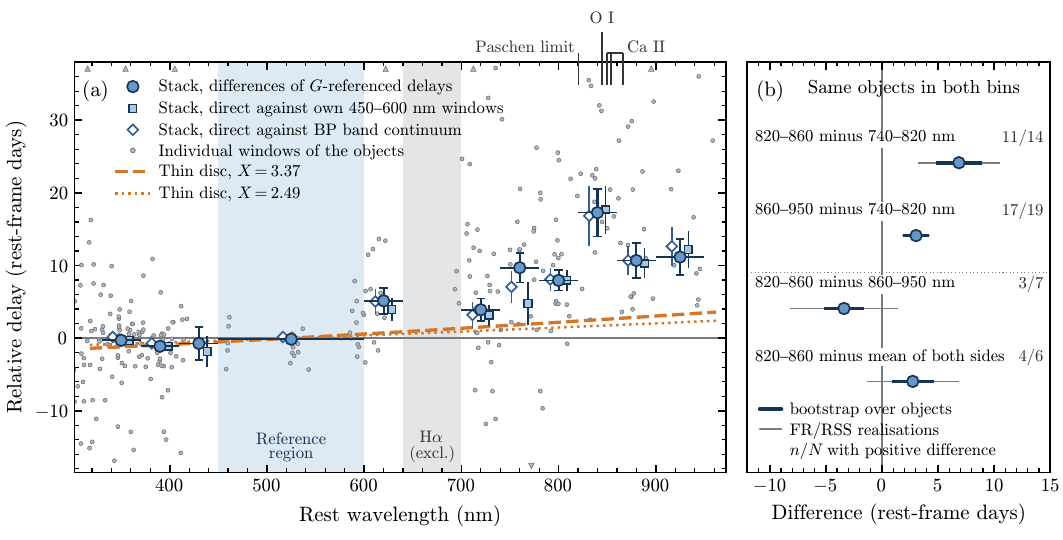}
\caption{Rest-frame continuum delays as a function of
wavelength. \textit{(a)} Delays relative to the 450--600\,nm
reference interval (shaded). Circles indicate the stacked
delays obtained from differences between the delays
measured relative to $G$. Squares and diamonds represent
direct measurements using the reference continuum windows
and the BP continua, respectively
(Appendix~\ref{app:windowdetails}).
Grey points represent individual continuum windows.
Vertical error bars indicate bootstrap uncertainties.
The grey band around H$\alpha$ is excluded.
Dashed and dotted lines show the $\lambda^{4/3}$
dependence normalised to the median thin-disc delay
of the restricted pair for $X=3.37$ and $X=2.49$,
respectively.
\textit{(b)} Differences between delays in selected
wavelength intervals for the same AGN. Thick and thin
bars indicate bootstrap and FR/RSS uncertainties,
respectively. Fractions indicate the number of AGN
with positive differences relative to the total.}
\label{fig:lagspectrum}
\end{figure*}

\subsection{Dependence on rest-frame wavelength coverage}\label{sec:restricted}\label{sec:lsrestriction}\label{sec:windowdelays}

At lower redshifts, the RP spectra probe longer
rest-frame wavelengths. To investigate whether
emission at these wavelengths contributes to the
longer measured delays, we constructed composite
light curves by combining line-free windows within
selected rest-frame wavelength intervals. We measured the delays
between pairs of these composite light curves following the same
ICCF methodology as for the BP and RP continua.
Two pairs combine all
line-free BP and RP windows, with and without restricting
the RP windows to rest-frame wavelengths below 740 nm. The
restricted pair covers 340--450 nm and 500--740 nm,
while the red pair covers 450--600 nm and 740--950 nm
(Table~\ref{tab:ratios}).

Figure~\ref{fig:restcoverage}a shows the median
rest-frame delays of these pairs in three redshift intervals.
For AGN at $z<0.5$, combining all line-free BP
and RP windows yields a median delay of 6.4\,d.
Restricting the RP windows to rest-frame wavelengths
below or equal to 740\,nm reduces the median delay
to 3.7\,d.

The restricted pair confines the measurement to the
same two rest-frame wavelength intervals in every
object. For AGN at $z<0.5$, we obtained 45 valid
lag estimates with a median rest-frame delay of 1.4\,d
(0.6--2.6\,d), compared with predicted medians of
1.1 and 1.6\,d for $X=2.49$ and $X=3.37$, respectively
(Fig.~\ref{fig:thindisc}b).
The median ratios of measured to predicted delays are
1.5 (1.0--2.1) and 1.0 (0.6--1.4), respectively,
and 2.3 and 1.6 when using the ICCF centroids.
Depending on the adopted disc normalisation and on
whether the FR/RSS median or the ICCF centroid is used,
the measured delays are thus 1.0--2.3 times
the thin-disc predictions, compared with 3.3--5.1
for the BP and RP continua.
The shorter delays are unlikely to result from a
reduced sensitivity to longer delays, since the
simulations recover injected rest-frame delays of
5 and 10\,d as 4.4 and 9.3\,d, respectively
(Fig.~\ref{fig:recovery}a).

When restricting the measurements to common rest-frame
wavelength intervals, the dependence of the delays on
redshift becomes considerably weaker
(Fig.~\ref{fig:restcoverage}b).
For the 43 AGN with valid estimates for all combinations
of continuum windows, the partial rank correlation
between delay and redshift at fixed luminosity changes
from $-0.55$ ($p=1.8\times10^{-4}$) for all line-free windows
to $-0.11$ ($p=0.49$) for the restricted pair.
This suggests that the longer rest-frame wavelengths
probed by the RP spectra at lower redshifts contribute
to the longer broadband delays measured in these AGN.

To assess whether uncertainties in the black-hole masses
could explain these differences, we repeated the analysis
using the original masses from the compilation and excluding
objects without measured masses
(Appendix~\ref{app:masses}).
In both cases, the delays measured over the common
rest-frame wavelength intervals remain considerably
closer to the thin-disc predictions than those measured
between the BP and RP continua.

\section{Continuum delays at longer wavelengths}\label{sec:lagspectrum}\label{sec:lsstack}\label{sec:statistics}

To resolve the delays in wavelength, we measured the
time delay of each continuum window, using the $G$-band
photometric light curve as a common reference. 
For each object, we adopted the weighted mean delay of 
the line-free windows between 450 and 600 nm in the rest 
frame as the reference delay. The relative delay 
$\Delta\tau$ of each window was obtained by subtracting 
this reference delay and dividing by $(1+z)$. The resulting 
rest-frame delays were averaged in wavelength bins, with 
uncertainties estimated by bootstrap resampling of the 
objects (Appendix~\ref{app:windowdetails}).

The continuum delays increase considerably towards
longer rest-frame wavelengths.
Figure~\ref{fig:lagspectrum}a shows the delays of the
line-free continuum windows relative to the 450--600\,nm
reference interval of each object, averaged in wavelength bins.
At shorter wavelengths, the delays are small, with
a value of $-1.1\pm0.5$\,d at 370--410\,nm.
They reach $3.9\pm1.5$\,d at 700--740\,nm and range
from 7.9 to 17.3\,d in the five bins between 740 and 950\,nm.
In simulations with no intrinsic delays between
the continuum windows, the upper 97.5\,\% limits
do not exceed 3.3\,d in these bins.

The longest delay of $17.3\pm3.3$\,d is measured at
820--860\,nm, close to the Paschen limit. However,
adjacent wavelength bins contain largely different
objects. Figure~\ref{fig:lagspectrum}b shows the
differences between delays measured in adjacent
wavelength bins for the same AGN.
The delay at 820--860\,nm is not significantly larger
than that at 860--950\,nm. We therefore find no clear
evidence for a distinct peak near the Paschen limit.
Instead, the delays generally increase with rest-frame
wavelength from approximately 600 to 950\,nm.

\label{sec:lsscaling}
For AGN at $z<0.5$, the median rest-frame delay between
the 450--600\,nm and 740--950\,nm continuum intervals
is 12.0\,d (6.8--13.7\,d), a factor of 10.4 and 6.9
larger than predicted by the thin-disc model for
$X=2.49$ and $X=3.37$, respectively.
Of the 40 AGN for which we measured the mean delay
of the continuum windows at 740--950\,nm, 38 show
positive delays. These delays increase with luminosity
at fixed redshift (partial rank correlation coefficient
of 0.44, $p=0.005$).
Figure~\ref{fig:restcoverage}c compares these continuum
delays with the published H$\beta$ delays for 34 AGN.
The two delays are positively correlated (rank correlation
coefficient of 0.54, $p=0.001$).
The continuum delays are typically a quarter of the
H$\beta$ delays, with a median ratio of 0.25 and
a 68\,\% interval of 0.22--0.29.

\label{sec:lsframe}\label{sec:lsleak}
Since the longer delays are measured in the reddest RP
windows, we cannot establish whether their wavelength
dependence is associated with rest-frame or observed-frame
wavelengths. We also investigated whether H$\alpha$
emission redistributed into the continuum windows
by the extended wings of the instrumental line-spread
function could explain these delays
(Appendix~\ref{app:redchecks}).
According to the published model of the mean instrumental
response, this emission accounts
for a median of 0.4\,\% of the variable flux in these
windows, whereas approximately 28\,\% would be required
to reproduce the measured delays.
Such contamination is therefore unlikely
to explain the longer continuum delays.

\section{Discussion}\label{sec:discussion}

Despite the sparse temporal
sampling, our results demonstrate that Gaia observations
can constrain the characteristic continuum delays of an
AGN population. Gaia DR4 is therefore complementary to
intensive reverberation mapping campaigns of individual
AGN, allowing us to investigate how continuum delays
depend on redshift, luminosity, and spectral properties.

\subsection{Implications for accretion-disc sizes}\label{sec:disc-td}\label{sec:disc-bias}

Continuum delays two to four times longer than predicted
by the standard thin-disc model have been reported from
intensive monitoring campaigns
\citep{Fausnaugh2016,Fausnaugh2018,Cackett2018,Cackett2020}
and from survey samples \citep{Jiang2017,Guo2022}.
Our measurements between the BP and RP continua yield
similarly large delays, exceeding the thin-disc
predictions by factors of 3.3--5.1 for AGN at $z<0.5$.
However, our results suggest that these differences
cannot be attributed solely to larger accretion discs.

The contribution of broad emission lines to the
photometric delays has been addressed in previous
studies by correcting the photometric fluxes for
line emission, selecting bands with relatively weak
line contributions, or using narrow-band filters
centred on continuum regions
\citep{Fausnaugh2016,Jiang2017,PozoNunez2019}.
The Gaia epoch spectra allow us to investigate
this contribution directly by comparing delays
measured with and without the strongest emission-line
complexes for the same AGN. Our results demonstrate
that broad emission lines can account for a substantial
fraction of the difference between photometric and
spectroscopic continuum delays.

The rest-frame wavelength coverage is particularly
important when comparing accretion-disc sizes measured
at different redshifts. Restricting our measurements
to common rest-frame wavelength intervals below
740\,nm brings the continuum delays considerably
closer to the thin-disc predictions. This suggests
that additional delayed emission at longer wavelengths
may lead to an overestimation of accretion-disc sizes,
particularly in low-redshift AGN observed with broad
optical filters covering these wavelengths.
Accretion-disc sizes consistent with the thin-disc
predictions for the adopted black-hole masses and
luminosities have also been reported for two quasars
at $z>2$, for which optical monitoring probes the
rest-frame ultraviolet emission
\citep{PozoNunez2025,PozoNunez2026}.

The selection of significant lag measurements can also
lead to an overestimation of accretion-disc sizes.
For $X=2.49$ and all redshifts, the median ratio of measured
to predicted delays increases from 4.4 to 8.9 when considering only
significant detections rather than all valid estimates.
A similar result was reported by \citet{Homayouni2019},
who obtained accretion-disc sizes consistent within
$1.5\sigma$ with the thin-disc prediction when fitting
all measured delays, but approximately three times
larger when considering only significant detections.

Our results do not fully resolve the
accretion-disc size discrepancy, since the delays measured
over common rest-frame wavelength intervals remain up to
a factor of 2.3 longer than the thin-disc predictions.
The comparison with the thin-disc model is also
subject to uncertainties in the black-hole masses,
including the intrinsic scatter of approximately
0.3\,dex associated with the virial factor.
Furthermore, the thin-disc approximation may not
be appropriate for AGN accreting above the
Eddington limit \citep{Cackett2020}.
Our simulations indicate that the FR/RSS median
tends to underestimate delays of the
order predicted by the thin-disc model.
Delays measured from long-term variability may
also differ from those obtained in intensive
monitoring campaigns \citep{Cackett2022}.
These considerations should be taken into account
when interpreting continuum delays as measurements
of accretion-disc sizes.

\subsection{Possible origin of the delays at longer wavelengths}\label{sec:disc-red}

The delays of 7.9--17.3\,d measured at rest-frame
wavelengths of 740--950\,nm suggest the presence of
an additional source of reprocessed emission.
Intensive RM campaigns of Seyfert galaxies typically
yield delays of a few days at the reddest optical
wavelengths
\citep{Fausnaugh2016,Cackett2018,HernandezSantisteban2020,Kara2021}.
However, considerably longer delays have been measured
when long-term variations are retained in the light
curves. In Mrk\,110, the delay between the $g$ and $z$
bands decreases from 8.0 to 0.9\,d after detrending
\citep{Vincentelli2021}. Similarly, in Fairall\,9,
the delay between the Str\"omgren $y$ and $I$ bands
decreases from approximately 7\,d to about half
this value \citep{Mandal2026}.
Since we did not detrend the \Gaia\ light curves,
our measurements are more appropriately compared
with delays derived from long-term variability.

Diffuse continuum emission from the BLR may contribute
significantly to the longer delays measured at red
wavelengths. Photoionisation models predict that this
emission can account for approximately 15--50\,\% of
the continuum around the Paschen limit, with characteristic
delays of about half the H$\beta$ delay
\citep{Lawther2018,Korista2019,Netzer2022}.
Our continuum delays at these wavelengths are typically
a quarter of the H$\beta$ delays, consistent with a
mixture of emission from the accretion disc and the BLR.
Although the models predict a decrease in the delays
redwards of the Paschen limit at 820.4\,nm, we find
no clear evidence for such a feature when comparing
measurements within the same objects. However, a sharp
discontinuity is not necessarily expected in the
observed lag spectrum \citep{Korista2019,Guo2022b}.

Emission lines within the continuum windows may also
contribute to the measured delays, including
\ion{O}{i} at 844.6\,nm, the \ion{Ca}{ii} triplet,
Paschen lines, and \ion{Fe}{ii} blends
\citep{Landt2008}. However, we measure long delays
also at wavelengths outside the intervals containing
the strongest of these features.
Thermal emission from hot dust may contribute
approximately 7\,\% of the flux in the $z$ band
\citep{Hoenig2014} and has been suggested as a
possible explanation for the long continuum delays
at longer wavelengths in Mrk\,817 and Fairall\,9
\citep{Netzer2024,Mandal2026}.

The available \Gaia\ observations do not allow us to
distinguish between these possible contributions.
The correlation with the published H$\beta$ delays
is consistent with a contribution from the BLR,
although it may partly reflect the common dependence
of both delays on luminosity.
Residual instrumental effects cannot be excluded.
Continuum delays involving rest-frame wavelengths
beyond approximately 700\,nm should therefore be
interpreted with particular caution when estimating
accretion-disc sizes, even after removing the
strongest emission-line complexes.

\section{Summary and conclusions}\label{sec:conclusions}

We investigated continuum reverberation in 62 AGN
using the epoch spectroscopy and photometry of Gaia DR4.
By comparing photometric and spectroscopic continuum
delays and their dependence on rest-frame wavelength,
we examined several effects that may contribute to
the apparent accretion-disc size discrepancy.
Our main results are as follows.

\begin{enumerate}

\item Despite the sparse temporal sampling, Gaia DR4
enables continuum reverberation mapping of AGN populations.
We obtained 47 valid spectroscopic continuum lag estimates,
of which 19 are statistically significant. The RP continuum
lags the BP continuum in 43 of the 47 AGN.

\item For AGN at $z<0.5$, the delays between the BP and
RP continua exceed the thin-disc predictions by factors
of 3.3--5.1. Restricting the measurements to common
rest-frame wavelength intervals of 340--450 and
500--740\,nm reduces these factors to 1.0--2.3,
depending on the disc normalisation and on whether
the FR/RSS median or the ICCF centroid is used.

\item The photometric delays are systematically longer
than the spectroscopic continuum delays by a weighted
mean of $3.3\pm1.0$\,d. Our simulations indicate that
the contribution of broad emission lines to the
photometric bands can account for approximately
half of this difference.

\item Selecting only significant lag measurements leads
to an overestimation of the characteristic continuum
delays. The 19 significant spectroscopic lag measurements
have a median delay of 12.5\,d, more than twice that
obtained from all valid estimates.

\item The continuum delays increase towards longer
rest-frame wavelengths, reaching values between
7.9 and 17.3\,d at 740--950\,nm relative to the
continuum at 450--600\,nm.
These delays are considerably longer than predicted
by the thin-disc model and are typically a quarter
of the published H$\beta$ delays. Diffuse continuum
emission from the BLR may contribute to the measured
delays at these wavelengths.

\end{enumerate}

\begin{acknowledgements}
FPN gratefully acknowledges the generous and invaluable support of the Klaus Tschira Foundation. FPN acknowledges funding from the European Research Council (ERC) under the European Union's Horizon 2020 research and innovation program (grant agreement No 951549).
This work has made use of data from the European Space Agency (ESA) mission Gaia (https://www.cosmos.esa.int/gaia), processed by the Gaia Data Processing and Analysis Consortium (DPAC, https://www.cosmos.esa.int/web/gaia/dpac/consortium). Funding for the DPAC has been provided by national institutions, in particular the institutions participating in the Gaia Multilateral Agreement.
\end{acknowledgements}

\bibliographystyle{aa}
\bibliography{Quasar_ADrm_GAIA4}

\begin{appendix}

\section{Sample selection and thin-disc model parameters}\label{app:sample}

\subsection{Selection criteria}\label{app:criteria}

For the selection of the 20 further AGN of the
initial sample, we considered objects with $G\leq17.5$
and published emission-line delays. For each AGN in
the candidate pool, we estimated the expected number
of visits from the number of BP transits contributing
to the mean photometry and the visit-to-transit ratio
of the initial sample. The expected measurement
precision was estimated from an empirical relation
with $G$ derived from the initial sample. The variability
amplitude was estimated from the scatter of the $G$-band
fluxes inferred from the published uncertainty of the
mean flux, after accounting for the scatter of non-variable
stars. To identify extended sources, we used the ratio
of the summed BP and RP mean fluxes to the mean
$G$-band flux. The adopted selection criteria are
summarised in Table~\ref{tab:stages}. The median ratio
of measured to predicted lag uncertainties is 0.96,
both for the full sample and for the 32 additional AGN,
whose uncertainties were predicted before retrieving
their epoch data.

\begin{table}
\caption{Stages of the AGN sample selection.}\label{tab:stages}
\centering

\begin{tabular}{p{0.80\hsize}r}
\hline\hline
Stage & $N$ \\
\hline
Compilation of RM targets & 1187 \\
\quad with a published emission-line lag & 465 \\
\textit{Gaia} DR4 source with epoch spectra, mean spectrum and epoch photometry & 744 \\
Secure association (candidate pool) & 732 \\
\hline
\multicolumn{2}{l}{Criteria applied to the candidate pool} \\
\quad $G=12.9$-$18.7$, the range in which the precision was measured & 146 \\
\quad Expected number of visits $\ge25$ & 492 \\
\quad Expected variability amplitude $\ge3\,\times$ expected visit error & 102 \\
\quad Host: $z\ge0.03$ and no excess of extended flux & 585 \\
\quad Monochromatic luminosity in the compilation & 728 \\
\quad All criteria & 57 \\
\hline
Initial sample & 30 \\
\quad satisfying all criteria & 25 \\
\quad not satisfying all criteria & 5 \\
Additional sample & 32 \\
\hline
Final sample & 62 \\
\hline
\end{tabular}

\tablefoot{The selection criteria were applied to all objects
in the candidate pool. The numbers indicate how many
objects satisfy each criterion independently.}
\end{table}

\subsection{Jet contamination and control-star selection}\label{app:flags}\label{app:stars}

To identify AGN with potentially significant contributions 
from jet emission, we used two classification indicators. 
Eight objects have a SIMBAD counterpart classified as a 
BL Lac object or blazar within a matching radius of 
$3^{\prime\prime}$. Three of these objects also have a 
counterpart in the fifth edition of the Roma-BZCAT 
within $5^{\prime\prime}$. These flags were used to 
assess the robustness of our results rather than to 
exclude objects from the sample.
The control stars were required to have a parallax 
signal-to-noise ratio greater than five and a renormalised 
unit weight error (RUWE) below 1.2. Sources flagged as 
non-single, blended, or variable were excluded. For each 
AGN field, we selected two control stars from the 50\,\% 
of candidates with the lowest $G$-band flux scatter. 
The control stars are generally redder than the AGN, 
with median $G_{\rm BP}-G_{\rm RP}$ colours of 1.10 
and 0.66, respectively.

\subsection{Masses and luminosities}\label{app:masses}

To ensure a homogeneous comparison with the thin-disc
predictions, we rescaled the published reverberation-based
black-hole masses to a common virial factor scale.
The original virial products were recovered from the
published masses and multiplied by $f=4.47$ for
measurements based on the line dispersion and by
$f=1.12$ for those based on the full width at half
maximum \citep{Woo2015}.
Masses derived from the line dispersion of the rms
spectrum were preferred.
Bolometric luminosities were estimated from the
monochromatic luminosities at 510\,nm, preferentially
using the host-galaxy-corrected measurements of
\citet{Bentz2013}, or at 300 and 135\,nm when these
were unavailable. We adopted bolometric correction
factors of 9.26, 5.15, and 3.81, respectively
\citep{Shen2011}.
The uncertainties in the predicted delays account for
the published measurement uncertainties, an intrinsic
scatter of 0.31\,dex in the virial factor
\citep{Shen2024}, and 0.10\,dex in the bolometric
correction, yielding a median uncertainty of 0.12\,dex.
Our implementation of Eq.~(\ref{eq:thindisc})
reproduces the prediction of \citet{Fausnaugh2016}
for NGC\,5548.

We verified the black-hole masses and luminosities
in the compilation against their original publications.
The masses of \citet{Kaspi2000} derived from the
rms spectra were replaced by those based on the virial
products of \citet{Peterson2004}, who reanalysed the
same data after removing residual narrow-line emission.
For PG\,1351+640 and PG\,1704+608, no reliable masses
were obtained in the latter study.
We also corrected three masses for which the full width
at half maximum had been incorrectly recorded as the
line dispersion. More recent measurements were adopted
for PG\,0804+761 \citep{Hu2021}, PG\,2308+098
\citep{Hu2025}, and PG\,0026+129 \citep{Hu2020}.
For PG\,0026+129, we adopted the virial product based
on the full width at half maximum of the rms spectrum,
following the authors' recommendation because of the
differences in line dispersion between the two years.
The adopted masses were selected independently of the
resulting Eddington ratios, which are 1.2 and 2.8 for
PG\,0804+761 and PG\,0026+129, respectively,
compared with 0.1--0.2 using the older masses of
\citet{Peterson2004}.

The adopted physical parameters differ from those of
the original compilation for 21 objects.
Twelve AGN have estimated Eddington ratios above unity,
seven of which were monitored specifically because of
their high accretion rates \citep{Hu2021,Hu2025}.
For five objects without measured black-hole masses,
we estimated their masses assuming an Eddington ratio
of 0.1. These objects are identified in
Table~\ref{tab:objects}, and the corresponding sample
statistics excluding them are given in
Table~\ref{tab:subsets}.

Table~\ref{tab:masscheck} compares the ratios of measured
to predicted continuum delays using the original and
revised physical parameters. For the restricted
wavelength intervals, the ratios change by at most 0.2,
while the largest broadband ratio decreases from 5.7
to 5.1. Our conclusions are therefore insensitive to
these revisions.

\begin{table*}
\caption{Median ratios of measured to predicted delays
at $z<0.5$ using the original and revised black-hole
masses and luminosities.}\label{tab:masscheck}
\centering

\begin{tabular}{lcccc}
\hline\hline
 & \multicolumn{2}{c}{FR/RSS median} & \multicolumn{2}{c}{Centroid} \\
Pair & $X=2.49$ & $X=3.37$ & $X=2.49$ & $X=3.37$ \\
\hline
BP and RP continua & 5.1 $\rightarrow$ 5.0 & 3.4 $\rightarrow$ 3.3 & 5.7 $\rightarrow$ 5.1 & 3.8 $\rightarrow$ 3.4 \\
All line-free windows & 4.3 $\rightarrow$ 4.2 & 2.9 $\rightarrow$ 2.8 & 5.3 $\rightarrow$ 5.1 & 3.6 $\rightarrow$ 3.4 \\
RP windows $\le740$\,nm & 2.8 $\rightarrow$ 2.5 & 1.9 $\rightarrow$ 1.7 & 3.7 $\rightarrow$ 3.0 & 2.5 $\rightarrow$ 2.0 \\
Restricted pair & 1.5 $\rightarrow$ 1.5 & 1.0 $\rightarrow$ 1.0 & 2.5 $\rightarrow$ 2.3 & 1.7 $\rightarrow$ 1.6 \\
Red pair & 11.2 $\rightarrow$ 10.4 & 7.4 $\rightarrow$ 6.9 & 11.2 $\rightarrow$ 9.4 & 7.4 $\rightarrow$ 6.3 \\
\hline
\end{tabular}

\tablefoot{Each entry gives the ratio obtained using the original
and revised physical parameters, before and after the
arrow, respectively. The measured delays are unchanged.
The wavelength pairs are defined in Table~\ref{tab:ratios}.}
\end{table*}

\section{Extraction of the light curves}\label{app:forward}

\subsection{Validation of the spectral modelling}\label{app:evaluation}\label{app:retrieval}

The data were retrieved through the DataLink service
of the Gaia archive \citep{deBruijne2026}.
Observation times are expressed as barycentric Julian
dates in TCB relative to BJD(TCB) 2455197.5.
The response $\tens{A}_j$ of Eq.~(\ref{eq:forward})
is selected for each transit according to its time,
field of view, CCD row, window class, and gate.
We restricted the analysis to the pseudo-wavelength
range of 0 to 60 without extrapolating the dispersion
relation. All spectral components were represented
by coefficient vectors in the basis of the mean
spectrum to ensure the cancellation of the large
elements of alternating sign in the response matrices.
This approach does not require the reconstruction
of individual epoch spectra.

We validated our implementation of the instrumental
response using ten AGN and their corresponding control
stars. We compared the number of samples, the $\chi^2$
values, and the spectral coefficients with those
published in the Gaia archive for the mean spectra.
The numbers of samples agree in all 20 cases for
the AGN and in 38 of the 40 cases for the control
stars. For the AGN, the median ratio of the $\chi^2$
values obtained using our response matrices and the
published spectral coefficients to those reported
in the archive is 1.02. Mean spectra obtained by
fitting the same transits used by the Gaia pipeline
differ from the published mean spectra by only
0.01--0.4\,\%.
For six control stars with $G=12.7$--14.2, our
$\chi^2$ values are 1.4--13 times larger than the
published values. These differences may arise from
the adopted measurement uncertainties or differences
between the instrumental responses used by the Gaia
pipeline and our implementation.
Differences in flux at the level of a few tenths of
a per cent would be comparable to the estimated
calibration uncertainties. We note that the internal
calibrators of the instrument model have $5<G<17$
\citeplong{GaiaDR4Documentation}, whereas our sample
extends to $G=18.7$.
The DR4 paper on the calibration of the BP and RP
spectra (De Angeli et al., in prep.) was not yet
available at the time of writing.

\subsection{Selection of transits}\label{sec:flags}

We selected epoch spectra with an available instrumental
response matrix and at least 30 valid samples.
Spectra with fatal processing flags (no data,
unrecoverable truncation or gate, predicted position failed,
no calibration, calibration failure) were excluded.
We also rejected spectra whose summed flux differed
from the median for the corresponding source and
photometer by more than six robust standard deviations
and a factor of 1.5, or whose reduced $\chi^2$ of the
scaled mean-spectrum fit exceeded five times the
corresponding median value.

Of the 11\,183 AGN epoch spectra with available
instrumental response matrices, 10\,547 satisfied
these criteria and were retained for the analysis.
We did not restrict our selection to transits used
by the Gaia pipeline to construct the mean spectrum,
as our tests showed no evidence of systematic bias
when including additional transits.

\begin{table*}
\caption{Visit uncertainties $\sigma$ and additional
calibration uncertainties $\phi$ of the AGN light curves,
expressed as percentages of the mean flux.}\label{tab:precision}
\centering

\begin{tabular}{lrrrrrrrrrr}
\hline\hline
 & & & \multicolumn{4}{c}{Spectroscopic continua} & \multicolumn{4}{c}{Epoch photometry} \\
$G$ & $N$ & $N_{\rm vis}$ & $\sigma_{\rm BP}$ & $\phi_{\rm BP}$ & $\sigma_{\rm RP}$ & $\phi_{\rm RP}$ & $\sigma_{\rm BP}$ & $\phi_{\rm BP}$ & $\sigma_{\rm RP}$ & $\phi_{\rm RP}$ \\
\hline
$<14.5$ & 9 & 34 & 0.9 & 0.2 & 1.4 & 0.3 & 1.0 & 0.1 & 0.4 & 0.0 \\
14.5--15.5 & 13 & 51 & 0.8 & 0.3 & 1.2 & 0.3 & 1.2 & 0.2 & 0.7 & 0.1 \\
15.5--16.5 & 22 & 39 & 1.1 & 0.3 & 1.7 & 0.3 & 1.8 & 0.3 & 1.3 & 0.1 \\
16.5--17.5 & 11 & 44 & 1.7 & 1.0 & 2.3 & 0.2 & 3.1 & 0.2 & 3.2 & 0.4 \\
$>17.5$ & 7 & 54 & 3.1 & 0.0 & 3.8 & 1.4 & 8.4 & 0.9 & 6.1 & 0.0 \\
\hline
All & 62 & 42 & 1.2 & 0.3 & 1.6 & 0.3 & 1.8 & 0.2 & 1.2 & 0.1 \\
\hline
\end{tabular}

\tablefoot{$N$ is the number of objects and $N_{\rm vis}$ the
median number of visits in the BP continuum.
The values of $\sigma$ and $\phi$ are the medians
over the objects of their median visit uncertainty
and estimated calibration uncertainty, respectively.
The photometric uncertainties include the Gaia DR4
renormalisation.}
\end{table*}

\subsection{Spectral decomposition and fitting}\label{app:components}

We decomposed the mean spectrum into a continuum
component and individual emission-line complexes.
Each complex was defined within a fixed rest-frame
wavelength interval, shifted according to the redshift
of the source. The underlying local continuum was
estimated by linear interpolation between the mean
fluxes in two adjacent sidebands, each three samples
wide. The emission above the local continuum was
tapered to zero over the outer half sample and
projected onto the spectral basis functions.
The continuum component was defined by the remaining
coefficients, such that the sum of all components
reproduces the published mean spectrum exactly.
A complex was included only if its excess exceeded
0.1 samples of continuum. Among the 62 AGN,
H$\alpha$ was modelled in 53 objects and H$\beta$
with [\ion{O}{iii}] in 47.
The pivot wavelength is defined by the mean of
$\ln\lambda$ weighted by the squared continuum,
such that this mean equals $\ln\lambda_p$.

The amplitudes of the spectral components were
determined by weighted least-squares fitting,
independently for each transit and photometer.
We adopted a Gaussian prior for the residual
background $\beta_j$, centred at zero with a
standard deviation of 0.9\,e$^-$\,s$^{-1}$ per sample.
This value was estimated from the scatter of the
background fitted as a free parameter for sources
fainter than $G=15.4$.
The published sample uncertainties were multiplied
by the square root of the median reduced $\chi^2$
for the corresponding source and photometer.
A continuum window was classified as line-free if
it lies redwards of Ly$\alpha$ and if none of the
modelled emission-line complexes or the additional
\ion{Si}{iv}+\ion{O}{iv}] and H$\gamma$ features
overlaps more than 10\,\% of its wavelength interval.

\subsection{Light curve uncertainties}\label{app:errorscale}

For each source and light curve, we computed the deviations
of individual transit measurements from their corresponding
visit means, considering only visits with at least two
transits. We then calculated the ratio of the robust scatter
of these deviations to the median formal uncertainty.
When this ratio exceeded unity, the formal uncertainties
were multiplied by the corresponding factor.
The median correction factors are 1.35 and 1.57 for
the BP and RP continua, respectively.
On average, each visit contains two usable transits.

\begin{figure}[!t]
\centering
\includegraphics[width=\hsize]{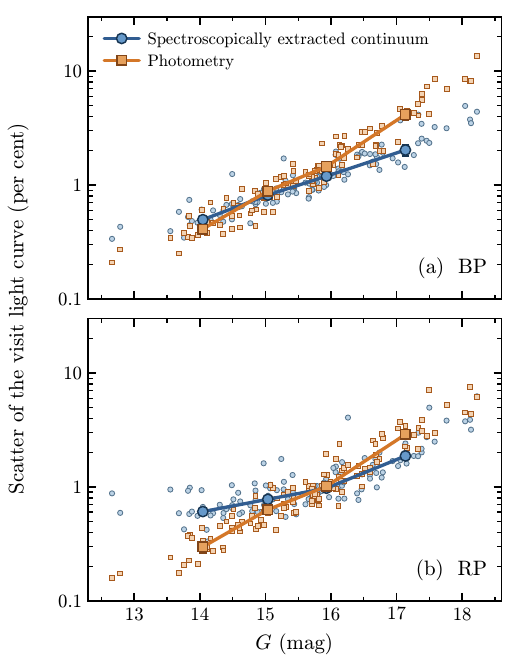}
\caption{Scatter of the control-star light curves as a
function of $G$ magnitude in BP \textit{(a)} and RP
\textit{(b)}. Circles represent the spectroscopically
extracted continua and squares the epoch photometry.
Large symbols indicate the median scatter in four
magnitude bins, with bootstrap uncertainties.}\label{fig:precision}
\end{figure}

For each control star and light curve, we estimated
the excess scatter between visits after accounting
for the measurement uncertainties as
\begin{equation}\label{eq:excessrms}
  \sigma_{\rm xs} = \left[\max\left(S^{2}-\left\langle\sigma_k^{2}\right\rangle,\,0\right)\right]^{1/2},
\end{equation}
where $S^2$ is the variance of the visit measurements
and $\langle\sigma_k^2\rangle$ is the mean squared
visit uncertainty. For each AGN, the additional
uncertainty due to calibration was estimated as the
mean $\sigma_{\rm xs}$ of its two control stars.
Table~\ref{tab:precision} summarises the visit
uncertainties and the estimated calibration
uncertainties as a function of $G$ magnitude.
Figure~\ref{fig:precision} shows the scatter of the
visit light curves of the control stars as a function
of $G$ magnitude for both photometers.

\subsection{Epoch photometry}\label{app:photometry}

We excluded BP and RP flux measurements with processing
flags indicating position prediction or calibration failures,
rejection from the mean photometry, or unrecoverable
truncation \citeplong{GaiaDR4Documentation}.
The published uncertainties were increased by adding
in quadrature the additional flux uncertainties provided
by Gaia DR4 \citep{GaiaDR4PhotErrRenorm}.
We also rejected measurements deviating from the median
flux by more than six robust standard deviations and
50\,\% of the median flux, retaining 4234 of 4601 BP
and 3775 of 4367 RP measurements.

The published $G_{\rm BP}$ and $G_{\rm RP}$ fluxes
include counts from spectral samples masked by the
Gaia pipeline. We calculated the ratio of counts in
masked samples and samples outside the valid modelling
range to those in the modelled samples.
This ratio is typically 0.1\,\% and exceeds 5\,\% in
2.7\,\% of the AGN spectra and 2.2\,\% of the control-star
spectra. For ratios above 30\,\%, the published photometric
fluxes exceed the extracted continua by a median of
35\,\% in the AGN, with similar behaviour in the control
stars. The extracted continua show no corresponding
excess relative to the $G$-band flux, suggesting that
the additional counts are not associated with intrinsic
source variability.

Adopting a threshold of 5\,\% resulted in the rejection
of 118 BP and 96 RP measurements from the AGN and 92
measurements from the control stars. The final AGN
photometric sample comprises 4116 BP and 3679 RP
measurements. The excluded measurements and their
corresponding ratios are available at the CDS.
The $G$ photometry and spectroscopic measurements
remain unchanged. After this selection, the mean
excess scatter of the control stars is 0.37\,\% in BP
and 0.22\,\% in RP, and the median correlation
coefficients between the photometric and extracted
continuum light curves are 0.99 and 0.97, respectively.

\section{Delay measurement and simulations}\label{app:simulations}

\subsection{Cross-correlation function}\label{app:iccf}

We restricted the cross-correlation analysis to light
curves containing at least 12 visits. At least ten overlapping data points
were required to compute each correlation coefficient.
The central 68\,\% interval of the delay distribution
was defined by the 15.87th and 84.13th percentiles
of the CCCD. We validated our ICCF implementation
against the corresponding routines in \texttt{pyRMTools}
using 200 pairs of simulated random light curves.
The resulting cross-correlation functions and centroids
agree to within $10^{-13}$.

\begin{figure*}
\centering
\includegraphics[width=\textwidth]{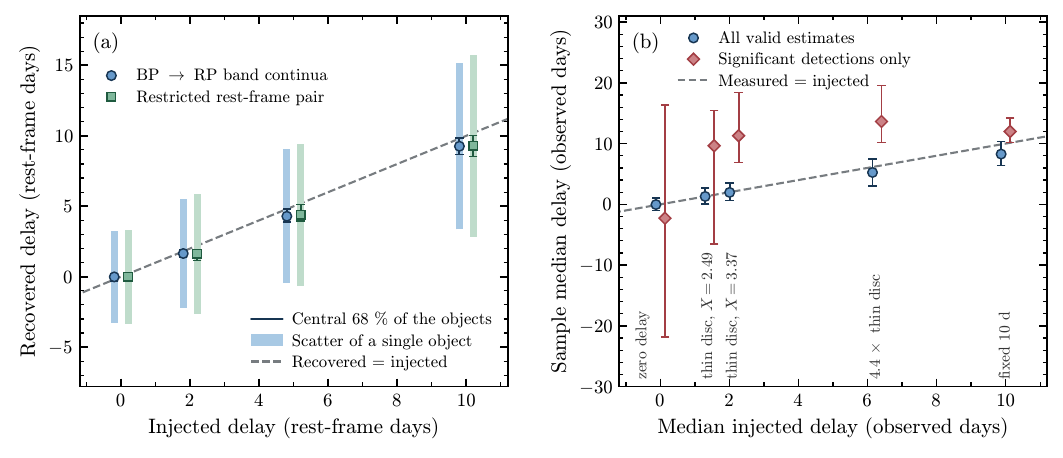}
\caption{Recovery of simulated delays using the observed
temporal sampling and measurement uncertainties.
\textit{(a)} Recovered versus injected rest-frame delays
for the BP and RP continua (circles) and the restricted
wavelength pair (squares, offset for clarity).
Symbols indicate the median for the 53 AGN at $z<0.5$,
thin bars the central 68\,\% interval across objects,
and broad pale bars the typical uncertainty of individual
delays.
\textit{(b)} Median observed-frame delays recovered from
200 simulated samples using all valid estimates (circles)
and only significant detections (diamonds).
Error bars indicate the central 95\,\% intervals.
Dashed lines indicate equality.}\label{fig:recovery}
\end{figure*}

\subsection{Uncertainties in the delay differences}\label{app:paired}

The paired FR/RSS analysis was restricted to visits
common to all four light curves, with a median of
32 visits per object. For each of the 500 realisations,
we selected the same random subset of visits for all
four light curves, randomised the fluxes according to
their Gaussian measurement uncertainties, and computed
both ICCF centroids. The uncertainty in the difference
between the photometric and spectroscopic delays was
estimated as half the width of the central 68\,\%
interval of the resulting distribution.

In our reference analysis, the flux perturbations were
drawn independently for each light curve. However,
correlated measurement uncertainties are expected
because the photometric and spectroscopic light curves
originate from the same Gaia transits. We estimated
these correlations from the visit residuals of the
four light curves for 123 control stars.
The median correlation coefficients between the
photometric and extracted continuum measurements
are 0.46 in both BP and RP, while those of the
remaining four pairs range from 0.03 to 0.14.
We repeated the paired FR/RSS analysis using correlated
flux perturbations drawn according to the median
correlation matrix derived from the control stars.
The uncertainties in the delay differences decrease
by a median factor of 0.86 because correlated
measurement errors can partially cancel.
The weighted mean of $\tau_{\rm phot}-\tau_{\rm spec}$
is $3.0\pm0.8$\,d, compared with $3.3\pm1.0$\,d
assuming independent measurement errors.
We obtained the same result of $3.0\pm0.8$\,d
when adopting the 84th percentile of the control-star
distribution for each correlation coefficient.
For the correlations considered here, assuming
independent measurement errors therefore provides
a conservative estimate of the uncertainties.

\subsection{Wavelength-dependent delays}\label{app:windowdetails}

Since the continuum delays of each object are measured
relative to a common $G$-band reference light curve,
their uncertainties are not statistically independent.
We account for this dependence through the paired
FR/RSS procedure.
To assess the robustness of these delays, we also
cross-correlated each continuum window directly with
two alternative reference light curves. The first is
the composite of the line-free continuum windows within
the 450--600\,nm rest-frame interval. The second is the
BP continuum, provided that its rest-frame pivot
wavelength lies within the same interval.
Since the continuum windows are defined in the observed
frame, adjacent rest-frame wavelength bins may contain
different subsets of AGN.

For the composite light curves, we estimated the delay
uncertainties using 400 FR/RSS realisations, reconstructing
the composites from the randomised continuum-window
light curves in each realisation.
A delay was considered significant if the ICCF centroid
of the original composite light curves lies outside
the central 95\,\% interval of the centroid distribution
obtained from 200 simulations assuming zero delay.

\subsection{Simulations}\label{app:refsims}\label{app:zerosetup}\label{app:fullsims}

The intrinsic continuum variability was modelled as a
damped random walk with covariance function
$\sigma^2\exp(-|\Delta t|/\tau_d)$, where $\sigma$ is
the asymptotic standard deviation and $\tau_d$ the
damping timescale. We estimated $\tau_d$ from the
$G$-band light curves, restricting it to 100--2000\,d.
The simulated light curves were generated on a 0.5\,d
grid and scaled to reproduce the observed excess
scatter in each band. We adopted a top-hat transfer
function centred on the injected delay, with a width
equal to the delay itself. Correlated BP and RP
measurement errors ($\rho=0.13$, estimated from
the control stars) were included through a common
error component within each visit.
Figure~\ref{fig:recovery}a shows the delays recovered from
such simulations for the individual objects.

Using the ICCF centroids, we tested three alternative
simulation assumptions: a power spectral density
steepening from $-2$ to $-3$ at high frequencies,
measurement errors drawn from the control-star visit
residuals, and an asymmetric transfer function.
In all three cases, the recovered median lies within
$\pm1.1$\,d for zero delay and between 9.0 and 9.2\,d
for an injected delay of 10\,d.

The 200 simulated samples of Sect.~\ref{sec:resclasses}
were generated for five prescribed delays
(Fig.~\ref{fig:recovery}b). These are zero delay, the
thin-disc predictions for $X=2.49$ and $X=3.37$, 4.4 times
the prediction for $X=2.49$, which is the median ratio of
measured to predicted delay (Table~\ref{tab:subsets}), and
10\,d in every object. Their delays were analysed using
the same FR/RSS procedure and classification criteria
as the observed delays (Sect.~\ref{sec:validity}),
but with 100 rather than 2000 realisations per pair
of light curves.
Increasing this number to 400 leaves the classification
unchanged in 99\,\% of the cases tested.
When computing $p_0$ for a zero-delay realisation,
we excluded that realisation from its reference
distribution.

\subsection{Effects of measurement noise and selection bias}
\label{app:degrade}\label{app:selection}

We modelled the noise variance of the epoch spectra as
the sum of a constant term and a term proportional to
the count rate. To simulate observations at fainter
magnitudes, we scaled the spectral samples of each
transit, added Gaussian noise according to the adopted
noise model, and included a constant background term.
The simulated spectra were processed in the same way
as the original observations. Without flux scaling or
additional noise, the procedure reproduced the original
ICCF centroids to within 0.4\,d.

For simulations adopting the thin-disc predictions,
the mean recovered delay of objects with measurements
outside their respective zero-delay intervals is
4.5 times that of the full simulated sample.
This factor decreases to 2.7 when the injected delays
are three times larger than the thin-disc predictions,
and to 1.5 when adopting a delay of 10\,d for every
object.

\subsection{Emission-line contribution to photometric delays}
\label{app:linesim}

For each AGN, we simulated the BP and RP continuum
light curves using the observed temporal sampling,
measurement uncertainties, and measured continuum delay.
The corresponding broadband photometric light curves
were constructed as
\begin{equation}
F_{\rm phot}(t) = (1-f)F_{\rm cont}(t) + f F_{\rm line}(t),
\end{equation}
where $F_{\rm cont}(t)$ and $F_{\rm line}(t)$ are
the relative continuum and emission-line light curves,
respectively, and $f$ is the fractional contribution
of the modelled emission lines to the band flux,
estimated from the DR4 mean spectrum.

The emission-line light curves were generated by
convolving the continuum light curves with a top-hat
transfer function centred on the adopted emission-line
delay. For RP, we adopted the published H$\alpha$
delay where available, and 1.5 times the published
H$\beta$ delay otherwise. For BP, we adopted the
published H$\beta$ delay.
For each AGN, we estimated the contribution of
emission lines to the photometric delay as the median
difference between the ICCF centroids of the simulated
photometric and continuum light-curve pairs over
200 realisations.

\section{Additional tests and individual measurements}
\label{app:checks}\label{app:measurements}

\subsection{Dependence on sample selection}
\label{app:subsets}\label{app:sets}\label{app:magtests}

To assess the robustness of our results, we repeated
the statistical analysis for different subsets of AGN,
as summarised in Table~\ref{tab:subsets}.

\begin{table*}
\caption{Continuum delays and ratios of measured to
predicted delays for different subsets of AGN.}
\label{tab:subsets}
\centering
\setlength{\tabcolsep}{3pt}
\begin{tabular}{lcc@{\hspace{2mm}}cr@{\hspace{2mm}}rrrccc}
\hline\hline
 & \multicolumn{2}{c}{$\tauspec/\tau_{\rm td}$}
 & \multicolumn{2}{c}{$\tauphot-\tauspec$}
 & \multicolumn{6}{c}{Restricted rest-frame pair} \\
Subset
 & $X=2.49$ & $X=3.37$
 & mean (d) & $N_{+}$
 & $N_{\rm cov}$ & $N_{\rm val}$ & $N_{\rm det}$
 & median (d) & $X=2.49$ & $X=3.37$ \\
\hline
All objects
 & 4.4 (3.7--5.1) & 2.9 (2.5--3.4)
 & $3.3\pm1.0$ & 28
 & 55 & 46 & 8 & 1.8 (0.7--2.9) & 1.7 & 1.1 \\
Criteria satisfied
 & 4.4 (3.7--5.1) & 2.9 (2.5--3.4)
 & $3.3\pm1.0$ & 26
 & 52 & 43 & 7 & 2.2 (0.6--3.1) & 1.8 & 1.2 \\
$z<0.5$
 & 5.0 (3.7--5.4) & 3.3 (2.5--3.6)
 & $3.3\pm1.0$ & 26
 & 53 & 45 & 8 & 1.4 (0.6--2.6) & 1.5 & 1.0 \\
$z<0.5$, no jet flag
 & 5.1 (4.1--5.6) & 3.4 (2.7--3.7)
 & $3.0\pm1.0$ & 23
 & 46 & 40 & 7 & 0.9 (0.5--2.5) & 1.3 & 0.9 \\
$z<0.5$, no jet flag,
 & 5.0 (3.7--6.1) & 3.3 (2.5--4.1)
 & $3.7\pm1.1$ & 19
 & 37 & 33 & 6 & 0.5 (0.4--2.4) & 0.7 & 0.4 \\
\quad $\dot m_{\rm E}\le1$
 & & & & & & & & & & \\
Measured masses
 & 4.9 (3.7--5.1) & 3.3 (2.5--3.4)
 & $3.3\pm1.0$ & 28
 & 52 & 44 & 8 & 2.3 (0.9--3.2) & 1.9 & 1.3 \\
\hline
Initial sample
 & 5.1 (4.9--5.6) & 3.4 (3.3--3.7)
 & $4.8\pm1.6$ & 16
 & 27 & 25 & 8 & 3.9 (2.6--4.7) & 2.5 & 1.7 \\
Additional sample
 & 3.7 (3.3--4.3) & 2.5 (2.2--2.9)
 & $2.3\pm1.2$ & 12
 & 28 & 21 & 0 & 0.5 (0.4--0.9) & 1.0 & 0.6 \\
\hline
$z\ge0.5$
 & $-0.1$ ($-2.9$--1.9) & 0.0 ($-1.9$--1.3)
 & $1.4\pm6.6$ & 2
 & 2 & 1 & 0 & 15.9 & 5.6 & 3.7 \\
\hline
\end{tabular}
\tablefoot{Statistics are based on valid FR/RSS delay
estimates, with central 68\,\% bootstrap intervals in
brackets. The weighted mean of $\tauphot-\tauspec$ is
given in observed-frame days, and $N_{+}$ is the number
of positive differences. For the restricted pair,
$N_{\rm cov}$, $N_{\rm val}$, and $N_{\rm det}$ denote
the numbers of objects with wavelength coverage, valid
estimates, and significant detections, respectively.
The corresponding median delays are in rest-frame days.}
\end{table*}

We further investigated the difference between the
continuum delays of the initial and additional samples.
The initial sample contains more luminous AGN, and the
measured delays increase with luminosity
(Sect.~\ref{sec:thindisc}). It also contains a larger
fraction of low-redshift objects, for which the RP
spectra cover redder rest-frame wavelengths, where we
measure longer delays (Sect.~\ref{sec:lagspectrum}).
Furthermore, the selection of 20 objects in the initial
sample considered their published emission-line delays.
The median rest-frame H$\beta$ delay is 70\,d for the
initial sample and 38\,d for the additional AGN.
Considering all 57 delay estimates, including the poorly
constrained ones, the median delays
of the two samples differ by 6.3\,d
(permutation test, $p=0.009$). After accounting for
the dependence on luminosity and redshift using a
linear model, a difference of 4.6\,d remains ($p=0.026$).
For the restricted rest-frame wavelength intervals,
the difference depends on whether the FR/RSS median
or the ICCF centroid is used.
At $z<0.5$, the median delays of the two samples
are 3.5 and 0.5\,d using the FR/RSS median, and
3.3 and 3.0\,d using the ICCF centroid.
All eight significant detections for the restricted
wavelength intervals belong to the initial sample.

The measured delays also correlate with apparent
magnitude (rank correlation coefficient of $-0.46$,
$p=0.001$). We investigated whether instrumental or
methodological effects could contribute to this
dependence. Degrading the epoch spectra of bright
AGN to the precision of fainter sources does not
substantially change their median ICCF centroid
(Appendix~\ref{app:degrade}).
The simulated samples do not reproduce the observed
partial correlations with luminosity and redshift,
and the control stars show no evidence of a dependence
of the BP--RP error correlation on apparent magnitude.
These tests provide no evidence that the observed
trends arise from the measurement procedure.

\begin{figure}[!t]
\centering
\includegraphics[width=\columnwidth]{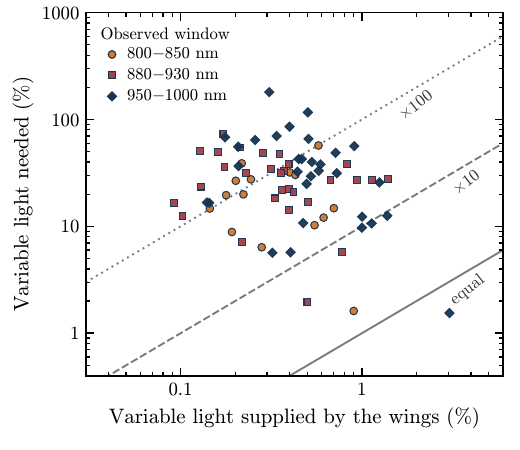}
\caption{Contribution of H$\alpha$ emission to continuum
windows through the extended wings of the RP line-spread
function. Each point represents a line-free window at
rest-frame wavelengths above 740\,nm. The predicted
fraction of variable flux is compared with that required
to reproduce the measured delay, assuming the published
H$\beta$ delay. Symbols distinguish the three observed-frame
wavelength intervals. The lines indicate equality and
factors of 10 and 100.}\label{fig:lsfwings}
\end{figure}

\subsection{Effect of photometric data selection on the delays}
\label{app:outliers}

The additional photometric quality criterion resulted
in the exclusion of 214 epoch flux measurements from
the AGN sample (Appendix~\ref{app:photometry}).
Of the 4705 visits, 78 no longer have a valid flux
measurement in one of the bands, while the visit
flux changes in 127 cases.
As an independent check, we identified anomalous
photometric measurements using the visit light curves.
A visit was flagged if the ratios of its $G_{\rm BP}$
or $G_{\rm RP}$ flux to the corresponding spectroscopically
extracted continuum flux and to the $G$-band flux
both deviated from their respective medians in the
same direction by more than five robust standard
deviations and more than 10\,\%.
Of the 36 visits identified in this way, 30 contain
at least one flux measurement rejected by our spectral
quality criterion. The remaining six visits were
retained because the adopted threshold was not exceeded.

Including the rejected epoch fluxes changes the
individual photometric delays by a median of 3.9\,d,
with differences exceeding 5\,d in 25 objects and
reaching up to 17\,d. The classification of the
delay measurements changes for 12 objects.
For example, the photometric delay of PG\,1440+356
decreases from 21.8 to 17.6\,d after applying the
additional quality criterion. However, the median
photometric delay of the sample changes only from
9.5 to 10.0\,d, while the weighted mean of
$\tau_{\rm phot}-\tau_{\rm spec}$ increases from
$2.7\pm1.1$\,d for 42 objects to $3.3\pm1.0$\,d
for 41 objects.
The delays derived from the spectroscopically
extracted continua and individual continuum windows
remain unchanged.
Table~\ref{tab:objects} lists the number of excluded
epoch flux measurements for each AGN.

\subsection{Origin of the delays at longer wavelengths}
\label{app:redchecks}\label{app:stackchecks}\label{app:frames}
\label{app:leakage}\label{app:lsfwings}

To assess the reliability of the stacked delay spectrum,
we simulated light curves using the observed temporal
sampling, measurement uncertainties, and excess scatter
of each continuum window. For each AGN, the $G$-band
and continuum-window light curves were generated from
a common damped random walk process. Under the assumption
of zero delay, the median stacked delays at rest-frame
wavelengths above 740\,nm deviate from zero by less
than 0.2\,d. An injected delay of 10\,d is recovered
with values between 8.8 and 9.9\,d. When restricting
the comparison to the same objects, the delay at
860--950\,nm exceeds that at 740--820\,nm by
$3.0\pm1.2$\,d, with positive differences in 17 of
the 19 objects.

We also investigated whether the wavelength dependence
of the delays is more closely associated with observed
or rest-frame wavelengths. Models assigning a single
delay to each rest-frame wavelength bin or observed-frame
continuum window yield similar $\chi^2$ values of
182 and 178, respectively.
Within a given observed-frame window, AGN at higher
redshifts probe shorter rest-frame wavelengths and
exhibit shorter delays. However, the differences
are smaller than twice their uncertainties, preventing
us from distinguishing between the two descriptions.

We estimated the contribution of emission lines to
the continuum windows above 740 nm (red continuum windows) using the response matrices
and spectral coefficient vectors of each transit.
The contribution of the modelled emission-line complexes
to the predicted counts is below 0.5\,\% for the
63 red continuum windows not adjacent to the
H$\alpha$ window. For adjacent windows, the estimated
contribution is predominantly negative, with a median
expected shift of the ICCF centroid of 0.0\,d.
Emission-line flux can also extend into neighbouring
continuum windows through the wings of the instrumental
line-spread function. According to the published model
of the mean Gaia instrument \citep{Montegriffo2026},
approximately 3\,\% of the counts of an emission line
at 722\,nm are distributed more than ten samples
away from its peak.

The median fraction of H$\alpha$ counts redistributed
into an individual red continuum window by the extended
wings is 0.66\,\%, with a maximum of 5.0\,\%.
The median expected shift in the measured delay is
only 0.25\,d, compared with a median observed delay
of 12.8\,d.
Figure~\ref{fig:lsfwings} compares the contribution
of variable H$\alpha$ emission predicted by the
instrumental model with that required to explain
the measured delays. We find no correlation between
the measured delays and the estimated H$\alpha$
contribution (rank correlation coefficient of 0.03,
$p=0.79$).
These estimates are based on the mean instrumental
response and do not account for variations between
individual transits or emission features not explicitly
included in the spectral decomposition, such as
\ion{O}{i} at 844.6\,nm, the \ion{Ca}{ii} triplet,
and the Paschen lines.
The extended wings also redistribute continuum emission
between neighbouring wavelength intervals, potentially
modifying the wavelength dependence of the measured
delays. Nevertheless, the estimated contribution from H$\alpha$
alone is insufficient to explain the long delays
observed at longer wavelengths.

\onecolumn
\begin{landscape}

\begin{longtable}{lrrrrcc@{\hspace{3mm}}crrc@{\hspace{3mm}}cc@{\hspace{3mm}}cc@{\hspace{3mm}}c}
\caption{Continuum delay measurements for the 62 AGN
in the sample, ordered by right ascension.}\label{tab:objects}\\
\hline\hline
 & & & & & & & \multicolumn{4}{c}{Spectroscopically extracted continua} & \multicolumn{2}{c}{Photometry} & \multicolumn{2}{c}{Restricted pair} & \\
Name & $z$ & $G$ & $N_{\rm vis}$ & $N_{\rm rej}$ & Set & Flags & $\tauspec$ & $\taucen$ & $p_0$ & Cl. & $\tauphot$ & Cl. & $\tau_{\rm res}$ & Cl. & $\tauphot-\tauspec$ \\
\hline
\endfirsthead
\caption{continued.}\\
\hline\hline
 & & & & & & & \multicolumn{4}{c}{Spectroscopically extracted continua} & \multicolumn{2}{c}{Photometry} & \multicolumn{2}{c}{Restricted pair} & \\
Name & $z$ & $G$ & $N_{\rm vis}$ & $N_{\rm rej}$ & Set & Flags & $\tauspec$ & $\taucen$ & $p_0$ & Cl. & $\tauphot$ & Cl. & $\tau_{\rm res}$ & Cl. & $\tauphot-\tauspec$ \\
\hline
\endhead
\hline
\endfoot
PG 0026+129 & 0.142 & 15.2 & 32 & 1 & I & E & $5.6_{-9.5}^{+10.6}$ & \dots & 0.16 & P & $4.8_{-11.1}^{+12.8}$ & P & $4.2\pm7.7$ & V & $-0.8\pm8.0$ \\
PG 0052+251 & 0.155 & 15.6 & 31 & 2 & I & -- & $5.4_{-8.8}^{+9.3}$ & 8.9 & 0.08 & V & $17.3_{-14.5}^{+15.6}$ & P & $3.9\pm5.6$ & V & $11.9\pm13.7$ \\
J0101+422 & 0.190 & 16.1 & 39 & 3 & II & -- & $1.2_{-11.1}^{+11.9}$ & 2.0 & 0.79 & V & $-1.1_{-15.3}^{+14.1}$ & V & $-3.4\pm7.3$ & V & $-2.3\pm7.5$ \\
DES J022514.39-044700.14 & 1.928 & 18.6 & 31 & 5 & II & -- & $-25.4_{-25.1}^{+56.7}$ & $-$32.9 & 0.02 & D & $-7.3_{-54.4}^{+59.1}$ & P & \dots & -- & $18.1\pm47.3$ \\
3C 120 & 0.033 & 14.6 & 30 & 2 & II & SZ & $2.7_{-8.8}^{+10.7}$ & 4.0 & 0.45 & V & $8.5_{-8.8}^{+9.5}$ & D & $0.4\pm3.3$ & V & $5.8\pm3.5$ \\
Akn 120 & 0.033 & 14.1 & 31 & 1 & II & -- & $12.2_{-12.1}^{+16.6}$ & 12.1 & 0.01 & D & $9.7_{-11.5}^{+15.0}$ & D & $-0.4\pm2.6$ & V & $-2.5\pm3.7$ \\
PG 0804+761 & 0.100 & 14.2 & 56 & 1 & I & E & $16.3_{-9.0}^{+10.3}$ & 15.5 & 0.01 & D & $20.0_{-9.5}^{+9.6}$ & D & $3.1\pm3.8$ & V & $3.7\pm5.4$ \\
S5 0836+71 & 2.172 & 16.7 & 55 & 0 & I & SZ & $-3.8_{-7.4}^{+5.9}$ & $-$3.0 & 0.15 & V & $-2.5_{-11.0}^{+10.4}$ & V & \dots & -- & $1.3\pm6.6$ \\
SDSS J090628.04+434225.0 & 0.890 & 17.1 & 33 & 4 & II & E & $10.8_{-25.7}^{+16.7}$ & 20.4 & 0.13 & V & $-4.5_{-23.4}^{+27.8}$ & P & \dots & -- & $-15.3\pm24.0$ \\
Mrk 110 & 0.035 & 14.8 & 41 & 2 & II & -- & $2.3_{-10.5}^{+10.0}$ & 4.4 & 0.27 & V & $9.0_{-9.4}^{+9.9}$ & D & $0.0\pm2.2$ & V & $6.7\pm3.2$ \\
PG 0947+396 & 0.206 & 16.8 & 34 & 2 & II & -- & $6.5_{-12.1}^{+12.5}$ & 10.2 & 0.10 & V & $15.6_{-18.5}^{+20.9}$ & D & $3.2\pm8.5$ & V & $9.0\pm17.7$ \\
SDSS J100254.51+324039.0 & 0.830 & 16.7 & 32 & 1 & I & E & $3.6_{-9.9}^{+12.7}$ & \dots & 0.45 & P & $6.7_{-13.7}^{+15.7}$ & P & $15.9\pm18.8$ & V & $3.1\pm16.8$ \\
SDSS J100955.45+302734.3 & 0.820 & 17.5 & 27 & 3 & I & -- & \dots & \dots & \dots & U & \dots & U & $25.3\pm22.7$ & P & \dots \\
J1026+523 & 0.259 & 17.7 & 45 & 3 & II & -- & $0.5_{-8.0}^{+7.2}$ & 3.3 & 0.88 & V & $9.3_{-10.9}^{+12.6}$ & V & $0.4\pm4.6$ & V & $8.8\pm11.0$ \\
J1059+665 & 0.340 & 17.4 & 53 & 3 & II & -- & $10.4_{-11.9}^{+10.0}$ & 12.3 & 0.08 & V & $17.2_{-14.4}^{+14.2}$ & V & $12.4\pm11.0$ & V & $6.7\pm16.8$ \\
3C 249.1 & 0.312 & 15.3 & 53 & 2 & I & E & $17.2_{-12.0}^{+11.7}$ & 18.6 & 0.01 & D & $17.9_{-16.2}^{+12.7}$ & D & $14.9\pm12.0$ & D & $0.7\pm16.8$ \\
PG 1115+407 & 0.154 & 16.3 & 33 & 1 & II & -- & $10.6_{-14.7}^{+15.1}$ & 12.0 & 0.06 & V & $10.3_{-17.5}^{+21.4}$ & D & $3.3\pm6.7$ & V & $-0.3\pm9.6$ \\
PG 1116+215 & 0.175 & 14.5 & 37 & 5 & I & E & \dots & \dots & \dots & U & \dots & U & \dots & U & \dots \\
PG 1121+422 & 0.225 & 16.3 & 39 & 3 & II & -- & $5.2_{-11.4}^{+11.9}$ & 7.6 & 0.31 & V & $9.0_{-11.0}^{+12.5}$ & V & $2.2\pm8.0$ & V & $3.8\pm9.5$ \\
J1203+455 & 0.343 & 17.2 & 44 & 2 & II & -- & $-0.2_{-15.9}^{+16.8}$ & 0.5 & 0.97 & V & $8.6_{-20.9}^{+20.9}$ & V & $0.1\pm9.5$ & V & $8.8\pm22.5$ \\
2E 1202.1+2811 & 0.165 & 16.5 & 39 & 4 & II & S & $3.7_{-13.2}^{+17.9}$ & 1.0 & 0.20 & V & $19.2_{-22.9}^{+20.1}$ & D & $3.5\pm6.9$ & V & $15.5\pm16.3$ \\
PG 1211+143 & 0.085 & 14.5 & 34 & 3 & II & -- & $3.9_{-7.6}^{+6.5}$ & \dots & 0.17 & P & \dots & U & $4.7\pm3.2$ & P & \dots \\
PG 1226+023 & 0.158 & 12.9 & 32 & 5 & I & SZ & $23.0_{-15.7}^{+13.0}$ & 25.8 & 0.01 & D & $39.8_{-13.9}^{+12.7}$ & D & $15.1\pm14.8$ & V & $16.8\pm13.1$ \\
VIII Zw 218 & 0.127 & 16.1 & 34 & 8 & I & -- & $0.6_{-11.9}^{+11.9}$ & 1.5 & 0.81 & V & $7.1_{-12.0}^{+11.8}$ & V & $-3.9\pm3.4$ & V & $6.5\pm7.4$ \\
PG 1307+085 & 0.155 & 15.7 & 31 & 4 & I & -- & $6.3_{-12.1}^{+13.1}$ & 4.1 & 0.08 & V & $29.5_{-17.6}^{+15.1}$ & D & $7.8\pm7.1$ & V & $23.1\pm11.2$ \\
PG 1322+65 & 0.168 & 15.7 & 49 & 3 & I & -- & $10.1_{-10.9}^{+10.9}$ & 12.4 & 0.03 & D & $9.6_{-14.8}^{+14.9}$ & V & $7.7\pm10.1$ & D & $-0.5\pm11.4$ \\
PG 1351+640 & 0.087 & 14.9 & 53 & 3 & I & A & $1.5_{-8.1}^{+8.3}$ & 2.6 & 0.48 & V & $4.5_{-8.2}^{+8.4}$ & P & $-2.0\pm6.2$ & V & $3.0\pm6.9$ \\
PG 1352+183 & 0.151 & 16.2 & 33 & 2 & II & -- & $-1.0_{-12.5}^{+11.8}$ & \dots & 0.80 & P & $-4.2_{-25.9}^{+12.3}$ & P & $-1.7\pm7.5$ & P & $-3.2\pm8.2$ \\
{[}HSN2016{]} J211.31+25.92 & 0.164 & 15.8 & 43 & 7 & II & E & $5.3_{-11.2}^{+11.2}$ & 5.6 & 0.13 & V & $14.3_{-11.7}^{+11.9}$ & D & $0.9\pm7.4$ & V & $9.0\pm7.7$ \\
PG 1404+226 & 0.098 & 16.1 & 35 & 6 & II & E & $1.0_{-10.4}^{+12.1}$ & 1.5 & 0.68 & V & $-0.7_{-11.3}^{+10.9}$ & V & $0.2\pm4.6$ & V & $-1.7\pm5.7$ \\
RM784 & 1.677 & 18.1 & 54 & 0 & I$^{\ast}$ & -- & $19.5_{-40.5}^{+40.6}$ & \dots & 0.12 & P & $28.9_{-51.1}^{+40.4}$ & D & \dots & -- & $9.4\pm56.8$ \\
PG 1411+442 & 0.089 & 14.8 & 59 & 2 & I & -- & $20.7_{-14.0}^{+12.7}$ & 20.3 & 0.01 & D & $19.2_{-11.8}^{+11.6}$ & D & $0.6\pm4.3$ & V & $-1.4\pm7.4$ \\
RM114 & 1.226 & 17.7 & 56 & 2 & II & A & \dots & \dots & \dots & U & $14.1_{-19.4}^{+33.0}$ & P & \dots & -- & \dots \\
RM272 & 0.263 & 18.7 & 56 & 4 & I$^{\ast}$ & -- & $0.4_{-47.2}^{+28.0}$ & 2.4 & 0.96 & V & $-4.5_{-31.1}^{+29.2}$ & V & $-6.1\pm20.0$ & V & $-4.8\pm40.5$ \\
RM250 & 1.285 & 17.7 & 59 & 4 & II & A & \dots & \dots & \dots & U & $30.8_{-46.8}^{+35.7}$ & P & \dots & -- & \dots \\
NGC 5548 & 0.017 & 14.4 & 35 & 0 & I$^{\ast}$ & -- & $4.9_{-12.9}^{+14.5}$ & 2.6 & 0.23 & V & $9.4_{-11.9}^{+13.1}$ & D & $7.9\pm6.7$ & D & $4.5\pm6.3$ \\
SBS 1425+606 & 3.192 & 16.1 & 51 & 1 & I$^{\ast}$ & E & $2.3_{-82.3}^{+75.2}$ & $-$4.4 & 0.87 & V & $16.0_{-75.0}^{+58.2}$ & V & \dots & -- & $13.7\pm83.4$ \\
PG 1426+015 & 0.086 & 14.4 & 31 & 2 & I & -- & $12.6_{-12.7}^{+12.4}$ & 11.9 & 0.01 & D & $24.7_{-11.5}^{+11.2}$ & D & $-1.0\pm5.1$ & V & $12.1\pm10.3$ \\
PG 1427+480 & 0.220 & 16.5 & 57 & 0 & I & -- & $11.5_{-11.1}^{+9.6}$ & 14.4 & 0.03 & D & $16.4_{-16.4}^{+16.1}$ & D & $-9.9\pm11.7$ & V & $4.9\pm16.9$ \\
Mrk 817 & 0.031 & 14.4 & 54 & 5 & II & -- & $4.5_{-4.0}^{+5.1}$ & 3.8 & 0.10 & V & $8.5_{-10.5}^{+15.3}$ & D & $0.5\pm2.2$ & V & $4.0\pm6.2$ \\
PG 1440+356 & 0.079 & 14.8 & 60 & 6 & I & -- & $12.5_{-14.0}^{+15.4}$ & 13.0 & 0.01 & D & $17.6_{-14.8}^{+15.1}$ & D & $4.7\pm4.9$ & D & $5.1\pm5.1$ \\
PG 1448+273 & 0.065 & 15.1 & 46 & 4 & II & E & $12.4_{-13.2}^{+17.0}$ & 11.3 & 0.01 & D & $7.5_{-11.9}^{+13.8}$ & D & $7.6\pm6.5$ & V & $-5.0\pm4.0$ \\
J1456+380 & 0.283 & 17.2 & 56 & 9 & II & -- & $-48.0_{-26.1}^{+42.2}$ & \dots & 0.01 & P & $-5.3_{-19.7}^{+17.5}$ & V & $-35.0\pm21.7$ & P & $42.7\pm21.8$ \\
PG 1519+226 & 0.135 & 15.8 & 41 & 4 & II & -- & $6.2_{-14.0}^{+15.4}$ & \dots & 0.13 & P & $11.3_{-13.7}^{+15.1}$ & P & $0.4\pm10.0$ & V & $5.1\pm11.6$ \\
J1526+275 & 0.231 & 16.8 & 54 & 1 & II & -- & $-2.0_{-18.6}^{+17.8}$ & $-$2.6 & 0.74 & V & $3.9_{-23.9}^{+24.9}$ & P & $-1.6\pm13.0$ & V & $5.9\pm29.3$ \\
PG 1535+547 & 0.038 & 14.5 & 58 & 4 & II & -- & $8.8_{-5.5}^{+5.2}$ & 9.7 & 0.01 & D & $11.3_{-5.1}^{+4.9}$ & D & $3.4\pm3.1$ & V & $2.5\pm2.4$ \\
J1540+355 & 0.164 & 16.7 & 54 & 1 & II & -- & $0.9_{-10.9}^{+10.5}$ & 7.6 & 0.72 & P & $1.0_{-18.4}^{+16.9}$ & V & $1.7\pm11.2$ & P & $0.1\pm15.6$ \\
PG 1545+210 & 0.264 & 16.0 & 44 & 6 & I & -- & $15.7_{-11.4}^{+12.8}$ & 14.9 & 0.01 & D & $14.5_{-11.0}^{+12.0}$ & D & $13.7\pm7.9$ & D & $-1.3\pm10.2$ \\
PG 1552+085 & 0.119 & 15.7 & 37 & 3 & II & E & $1.2_{-12.6}^{+13.5}$ & 6.3 & 0.67 & V & $3.4_{-14.1}^{+12.9}$ & V & $0.8\pm7.9$ & V & $2.2\pm8.9$ \\
PG 1613+658 & 0.129 & 15.1 & 52 & 10 & I & -- & $2.1_{-10.6}^{+11.2}$ & 3.2 & 0.34 & V & $5.9_{-16.3}^{+13.0}$ & V & $-3.8\pm3.4$ & V & $3.8\pm12.2$ \\
PG 1612+261 & 0.131 & 15.7 & 56 & 11 & I & -- & $14.4_{-9.2}^{+9.8}$ & 14.1 & 0.01 & D & $17.1_{-10.0}^{+10.7}$ & D & $0.5\pm3.2$ & V & $2.7\pm3.8$ \\
J1619+501 & 0.234 & 17.5 & 50 & 1 & II & -- & $4.9_{-18.8}^{+18.4}$ & 4.8 & 0.34 & V & $-13.1_{-67.6}^{+30.8}$ & V & $2.4\pm13.7$ & V & $-18.0\pm33.3$ \\
PG 1617+175 & 0.114 & 15.2 & 41 & 15 & I & -- & $10.7_{-10.2}^{+11.0}$ & 11.3 & 0.01 & D & $24.7_{-10.9}^{+11.8}$ & D & $2.6\pm3.2$ & V & $14.0\pm5.2$ \\
PG 1626+554 & 0.132 & 15.6 & 53 & 3 & I & -- & $10.2_{-6.4}^{+8.6}$ & 9.5 & 0.01 & D & $22.4_{-10.9}^{+8.9}$ & D & $4.8\pm2.3$ & D & $12.2\pm6.2$ \\
PG 1704+608 & 0.371 & 15.1 & 51 & 3 & II & SA & \dots & \dots & \dots & U & \dots & U & \dots & U & \dots \\
3C 390.3 & 0.056 & 15.5 & 52 & 9 & I$^{\ast}$ & S & $16.9_{-9.1}^{+9.1}$ & 17.3 & 0.01 & D & $15.2_{-15.4}^{+13.5}$ & D & $1.4\pm3.5$ & V & $-1.7\pm8.6$ \\
J1935+531 & 0.248 & 16.2 & 52 & 2 & II & A & $1.6_{-10.4}^{+10.8}$ & 1.9 & 0.83 & V & $0.8_{-10.3}^{+10.2}$ & V & $-1.0\pm10.0$ & V & $-0.8\pm9.3$ \\
Mrk 509 & 0.034 & 13.8 & 32 & 0 & I & -- & $4.4_{-8.4}^{+10.1}$ & 3.9 & 0.18 & V & $2.9_{-7.3}^{+12.1}$ & V & $4.7\pm5.1$ & D & $-1.5\pm4.4$ \\
PG 2130+099 & 0.061 & 14.4 & 36 & 4 & I & -- & $7.4_{-10.3}^{+19.2}$ & 4.0 & 0.04 & D & $22.7_{-16.9}^{+14.3}$ & D & $0.1\pm3.9$ & V & $15.4\pm14.4$ \\
PG 2233+134 & 0.325 & 16.2 & 29 & 1 & II & E & $5.4_{-14.2}^{+15.8}$ & \dots & 0.43 & P & $37.2_{-33.0}^{+19.9}$ & P & $3.7\pm13.1$ & P & $31.7\pm22.5$ \\
PG 2251+113 & 0.326 & 15.6 & 37 & 4 & II & S & $24.2_{-11.7}^{+13.5}$ & \dots & 0.01 & P & $30.1_{-12.3}^{+10.6}$ & P & $24.2\pm15.7$ & P & $5.9\pm18.6$ \\
PG 2308+098 & 0.433 & 16.0 & 38 & 2 & I & S & $14.7_{-14.3}^{+11.7}$ & 18.3 & 0.01 & D & $11.3_{-14.5}^{+13.6}$ & P & $14.9\pm10.5$ & D & $-3.4\pm11.5$ \\
\end{longtable}

\tablefoot{$z$ is the redshift from the compilation,
$G$ the DR4 mean magnitude, $N_{\rm vis}$ the number
of visits in the BP continuum, and $N_{\rm rej}$ the
number of excluded $\gbp$ and $\grp$ epoch fluxes
(Appendix~\ref{app:photometry}).
Sets I and II denote the initial and additional samples,
respectively. An asterisk identifies the five AGN
retained from the initial sample despite not satisfying
all selection criteria.
The flags indicate a SIMBAD classification as a BL~Lac
object or blazar (S), a Roma-BZCAT counterpart (Z),
an Eddington ratio above unity (E), or a black-hole
mass inferred from an assumed Eddington ratio (A,
Appendix~\ref{app:masses}).
The delays $\tauspec$ (spectroscopically extracted BP
and RP continua) and $\tauphot$ ($\gbp$ and $\grp$ epoch
photometry) are the FR/RSS medians with their central
68\,\% intervals, expressed in observed-frame days.
$\taucen$ is the ICCF centroid of the original light
curves and $p_0$ is the two-sided p-value under the
null hypothesis of zero delay.
$\tau_{\rm res}$ is the rest-frame delay between
340--450 and 500--740\,nm, with an uncertainty given
by half the central 68\,\% interval.
The measurement classes are significant detection (D),
valid but non-significant estimate (V), poorly
constrained estimate (P), and unsuccessful measurement (U).
A dash indicates insufficient wavelength coverage
for the restricted pair, and dots indicate undefined
quantities. The last column gives the difference
between the broadband delays with its paired uncertainty.
The machine-readable table at the CDS also includes
the FR/RSS success fractions, photometric centroids
and corresponding p-values, delays for the other
wavelength pairs and their predictions, adopted
black-hole masses and their classifications,
bolometric luminosities, coordinates, and
\Gaia\ DR4 source identifiers.
The light curves and excluded epoch fluxes are
also available at the CDS.}
\end{landscape}
\twocolumn

\end{appendix}

\end{document}